\documentclass[
  aps,
  prx,
  reprint,
  superscriptaddress,
  longbibliography,
  amsmath,
  amssymb,
  amsfonts,Е
  floatfix
]{revtex4-2}

\usepackage[T1]{fontenc}
\usepackage[utf8]{inputenc}
\usepackage{bm}
\usepackage{mathtools}
\usepackage{physics}
\usepackage{graphicx}
\usepackage{xcolor}
\usepackage[colorlinks=true,allcolors=blue]{hyperref}
\usepackage[capitalize,nameinlink]{cleveref}

\usepackage{comment}

\usepackage{ragged2e}

\newcommand{\mop}[1]{\hat{\mathcal{#1}}}

\usepackage{multirow}

\newcommand{\DFI}{Departamento de F\'isica, Facultad de Ciencias F\'isicas y Matem\'aticas, Universidad de Chile, Santiago 8370448, Chile}

\newcommand{\MIRO}{Millennium Institute for Research in Optics–MIRO, Universidad de Chile, Chile}

\newcommand{\ITMO}{School of Physics and Engineering, ITMO University, Saint Petersburg 197198, Russia}

\begin{document}

\title{Reaching quantum speed limit in a photonic lattice}

\author{Eris Rom\'an-Cort\'es}
\altaffiliation{These authors contributed equally to this work}
\affiliation{\DFI}
\affiliation{\MIRO}

\author{Maxim Mazanov}
\altaffiliation{These authors contributed equally to this work}
\affiliation{\ITMO}

\author{Andrei A. Stepanenko}
\affiliation{London Institute for Mathematical Sciences, Royal Institution, London, UK}
\affiliation{\ITMO}

\author{Lucas~Hern\'andez-Pranzini}
\affiliation{\DFI}
\affiliation{\MIRO}

\author{Rodrigo A. Vicencio}
\email{rvicencio@uchile.cl}
\affiliation{\DFI}
\affiliation{\MIRO}

\author{Maxim A. Gorlach}
\email{m.gorlach@metalab.ifmo.ru}
\affiliation{\ITMO}

\begin{abstract}

Optical waveguide lattices provide a natural platform to encode and coherently transfer optical information. While propagation of optical signals along the waveguides is inherently fast, the transfer in the transverse direction requires engineered couplings and sufficient propagation lengths. The tight-binding nature of waveguide lattices sets an upper limit on the speed of such transfer known as the quantum speed limit. Being an active topic of theoretical research, this limit remained elusive in experiments. Here, we  implement experimentally the lattice of 10 optical waveguides demonstrating the transfer of optical excitation from the first to the last waveguide close to quantum speed limit, outperforming alternative transfer strategies and abandoning the assumption of adiabaticity.
\end{abstract}

\maketitle

% -------------------------------------------------
% Main text
% -------------------------------------------------

\section{Introduction}

The ability to prepare, transform and read-out photonic states in arrays of optical waveguides provides a versatile 
platform for optical computing, classical and quantum optical signal processing~\cite{Bogaerts2020Oct,Yang2026Jul,Youssry2025May}. %~\cite{Aaronson}. 
In these systems, the optical state is encoded in the vector of complex field amplitudes excited in the waveguides, while the transformation of that input is realized through the propagation along the waveguides~\cite{Christodoulides_2003,Longhi_2009,Szameit2010Jul}. %~\cite{Yang2024Jan,Yang2025Feb}. 

An important transformation of this kind is the coherent transfer of  input photonic state in the transverse direction. Due to the evanescent coupling between the waveguides and tight-binding nature of the problem, the speed of such transfer is inherently limited~\cite{Deffner2017,Bukov2019}. This increases the footprint and requires  optimization of the structure.
%~\cite{LiebRobinson_1972,Bravyi_2006}

The problem of light propagation along the waveguides is described by the same equations as  the temporal evolution of a quantum system with the respective tight-binding Hamiltonian. This was previously harnessed for Floquet engineering~\cite{Rechtsman2013,Maczewsky2017,Mukherjee2017} and topological pumping~\cite{Cerjan2020Oct,Sun2022Sep}. 
Thus, the propagation of photonic state maps onto the excitation transfer in quantum tight-binding lattices, which has rich history and various solutions depending on the assumptions, additional requirements and imposed constraints.

One of the celebrated solutions is perfect state transfer (PST) protocol~\cite{Christandl2004May,Roy2025Mar} and its generalizations~\cite{Christandl2005Mar,Kay2006Mar,Karbach2005Sep,Vinet2012Jan,Christandl2017Sep}, 
which assume static inhomogeneous pattern of the nearest-neighbor couplings and longer range interactions in generalized versions. These protocols transfer the excitation from the leftmost to the rightmost site with the maximal fidelity. 
While static couplings make this protocol especially suitable for optical implementation~\cite{Bellec2012Nov,Perez-Leija2013Jan,Chapman2016Apr}, this transfer strategy is not the fastest one under general physical constraints.

%Petrosyan2010Apr,
Another intuitive approach is stepwise switching of the couplings, when at each moment of time only one coupling is active~\cite{Mukherjee2017,Throckmorton2020Jul}. This moves the excitation sequentially from site to site and ensures perfect fidelity of the transfer. However, abrupt switching of the couplings is 
challenging to implement in compact waveguide arrays without strong waveguide bending and associated significant propagation losses~\cite{Arriola2013Feb}.

A separate direction 
is adiabatic state transfer, in which longitudinal modulation of the waveguides steers the optical state along an instantaneous eigenstate of the lattice while suppressing nonadiabatic transitions. This principle underlies coherent tunneling by adiabatic passage (CTAP) and 
spatial stimulated Raman adiabatic passage (STIRAP)~\cite{Longhi2007Nov,Menchon-Enrich2011Dec,Chung2012Oct,Menchon-Enrich2013Aug}.

While the adiabaticity ensures disorder-robustness, the transfer remains quite slow and a natural idea is to accelerate the process while keeping approximate adiabaticity~\cite{Ventura-Meinersen2025Dec,Liu_2026}. 
A possible route is to use shortcuts to adiabaticity (STA) technique~\cite{Guery-Odelin2019Oct,Chung2019Sep,Taras2021Jan,Berry2009Aug}, where counterdiabatic terms are implemented via additional next-nearest-neighbor couplings~\cite{DAngelis2020Sep,Romero2024Mar} or by other means~\cite{Liu2025Jul,Guo2024Oct,Xu2024Sep,Stefanatos2014Aug},
while the interference between nonadiabatic transitions could be tuned to cancel the overall nonadiabatic effect~\cite{Zhang2026Aug}. 
These ideas have recently found implementations in various waveguide architectures~\cite{GAC_2025,SUAD_2025,AdInf_2024,QMetr_2024,ACL_2025,APLSSHdiamond}. 
However, the intuition on the form of the optimal control relies on the adiabatic picture and the optimization space is mostly limited to near-adiabatic scenarios, which could prevent reaching the global optimum.

In this Article, 
we apply the tools from a different field of quantum optimal control theory~\cite{Werschnik2007,Boscain2021} 
and specifically the quantum brachistochrone method~\cite{Carlini2006,Wang2015,Yang2022,Malikis2024,Wang2021,Lam2021Feb, Stepanenko2025}, 
which has recently consolidated as an efficient technique to find time-optimal dynamics of small- and large-scale~\cite{stepanenko2025arxiv} quantum systems. 
Building on that approach, we implement the 
waveguide lattice which transfers the excitation 
close to the minimal possible propagation length, closely approaching the \textit{quantum speed limit} (QSL)~\cite{MandelstamTamm_1945,Margolus1998,Deffner2017,Bukov2019,AcostaCoden2021Jan,ZhenWang2025,Xiang2024Jun}.

\begin{figure*}[t!]
    \centering
    \includegraphics[width=0.90\textwidth]{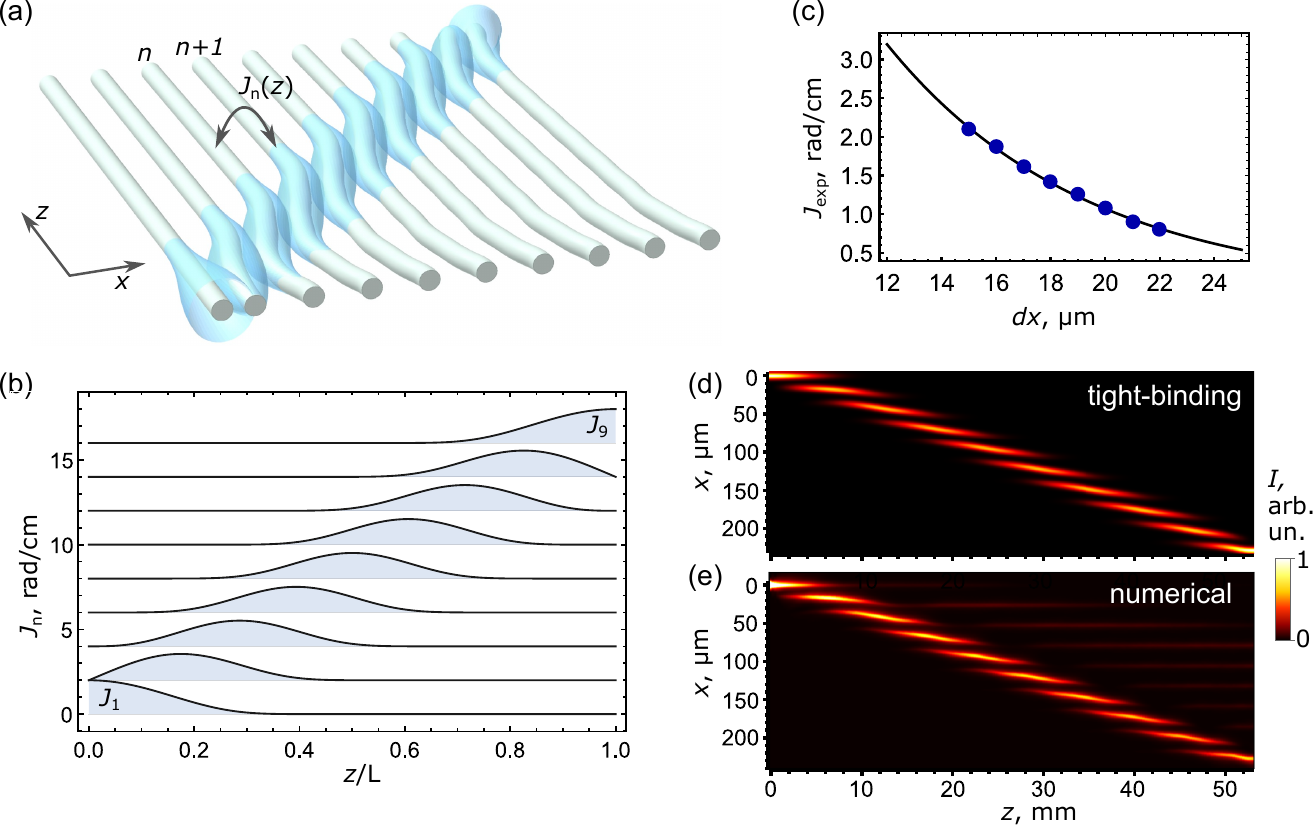}
    \caption{{\bf Optimal excitation transfer in a lattice of evanescently coupled optical waveguides.}
    (a)~Lattice geometry and schematic image of the optical optimal state transfer. Waveguide geometry and field amplitudes (shown in blue) correspond to the experimental design and tight-binding results, respectively.
    (b)~Couplings vs distance for the theoretical tight-binding protocol with $J_0 = 2$~rad/cm. Each $n^{\rm th}$ coupling curve is shifted vertically by $J_0 (n-1)$ for visual clarity. 
    (c)~Experimentally retrieved coupling between the two waveguides with horizontal-polarization modes at $730$~nm as a function of inter-waveguide distance (blue dots). The curve shows the exponential fit $J = \gamma e^{-\kappa \, dx}$ with $\gamma = 16.49$~rad/cm and $\kappa = 0.137$~${\rm \mu m}^{-1}$.  
    (d)~Field distributions calculated from the tight-binding model 
    and (e)~numerical profiles obtained via the beam propagation method at the design wavelength $730$~nm. 
   }
    \label{fig:Fig1}
\end{figure*}

%The quantum speed limit 
QSL naturally depends on the constraints, imposed on the system. In our analysis, we assume that the lattice consists of waveguides with identical propagation constants, coupled only to their nearest neighbors via distance-dependent couplings $J_i(z)$ [Fig.~\ref{fig:Fig1}(a)]. These nearest-neighbor couplings are constrained by the condition
\begin{equation}\label{eq:Constraint}
 \sum_{i=1}^{N-1} J_i^2 (z) = \tilde{J}^2(z) \leq J_0^2. 
\end{equation}
Such quadratic constraint is well-motivated for the waveguide lattices, as it yields smooth controls $J_i(z)$, which do not require large waveguide curvature and reduce associated propagation losses.

To quantify the transfer length and compare our protocol with a variety of others reported in the literature, we construct the dimensionless quantity $\mathcal{R}$, which we call resource and whose numerical value depends on the type of the protocol. By analyzing the existing literature, we prove that our protocol utilizes the minimal resource, yielding the fastest possible transfer compared to the known implementations.

We realize the designed lattice experimentally, confirming nearly-perfect excitation transfer in the form of a tightly localized wavepacket. The fidelity of the transfer $F \sim 0.9$ for the $10$-site lattice is limited mostly by the waveguide curvature effects, which introduce losses.

We prove optimality of our protocol and derive an analytical lower bound on the transfer time which approaches our numerical solution within approximately $2\%$ for large array lengths $N$. In this way we demonstrate that the excitation is transferred close to the ultimate speed possible in this type of lattices under the constraint Eq.~\eqref{eq:Constraint}.

\section{Optical optimal protocol}

The optimal transfer protocol, including coupled dynamics of the couplings $J_i(z)$ and intensities $I_i(z)$, is obtained by solving  quantum brachistochrone equations (QBE) numerically as outlined in Methods.

The calculated couplings are depicted in Fig.~\ref{fig:Fig1}(b) and feature a smooth dependence on the propagation coordinate $z$, being suitable for waveguide implementation. The associated intensity distribution $I_i(z)$ remains localized in the transverse direction. At the same time, only few couplings have substantial magnitude at each propagation coordinate $z$, effectively utilizing the available coupling resource.

To implement the calculated couplings in an experiment, we first fabricate waveguide dimers using the femtosecond laser writing technique~\cite{szameit_discrete_2005} and extract the coupling constants from power oscillations along $z$ after exciting a single waveguide within the dimer. The retrieved dependence of the coupling between the adjacent waveguides on the distance $dx$ between them 
is well fitted by the exponential formula 
$J = \gamma e^{-\kappa \, dx}$, as shown in Fig.~\ref{fig:Fig1}(c), see Methods for details of the coupling calibration.

The shape of the curved waveguides characterized by the coordinates $x_i (z)$ is obtained from the inverse function $dx(J)$ as $x_{i>1} (z) = \sum_{j=1}^{i-1} dx(J_{j}(z))$, setting $x_1 (z) = 0$ for the first waveguide. To prevent light scattering at sharp bends, an additional smoothening of these curves is performed (see Supplementary Materials). The resulting waveguide geometry is shown in Fig.~\ref{fig:Fig1}(a).

Next we compute the propagation of light initially injected in the first waveguide through the designed system. Our tight-binding and numerical simulations [Fig.~\ref{fig:Fig1}(d) and (e), respectively] reveal that the optical state is transferred in the transverse direction with an almost constant center-of-mass speed, as a tightly localized wavepacket that occupies only few waveguides at each~$z$. 

Figure~\ref{fig:Fig1}(e) shows the intensity profiles obtained numerically using the beam propagation method (BPM). The simulations reproduce the main transport features expected from the tight-binding theoretical model, with small amount of scattering into the bulk waveguides arising primarily from curvature-induced inhomogeneities that introduce an effective on-site potential in the tight-binding description. The waveguide parameters were chosen to approximately reproduce an experimentally observed dimer dynamics, yielding the refractive index contrast of $\Delta n = 5.8 \times 10^{-4}$ and transverse dimensions of $2w_x=2.0~\mu$m and $2w_y=4.8~\mu$m. Numerical  simulations employ a scalar paraxial wave equation with a background refractive index of $n_0=1.48$ (borosilicate glass) and further details provided in the Supplementary Materials.

By construction, the presented protocol is locally optimal, i.e. small perturbations of the protocol do not make the transfer faster, even if they keep the fidelity equal to 1. However, as is typical in optimal control problems, it is not guaranteed that the obtained optimum is global. Potentially, there may exist other solutions to QBE, which provide even faster transfer.

Nevertheless, extensive numerical searches over distinct brachistochrone branches suggest that the obtained solution is the {\it global} optimum
approaching a rigorous lower bound on the propagation speed
\begin{equation}
\label{bound}
    J_0L\ge\pi(N-1)/(2\sqrt{2}) \approx 1.11072\, (N-1)
\end{equation}
within few percent (see Supplementary Materials for derivation). 
Specifically, the numerically obtained $10$-site normalized transfer length 
$J_0 L = 10.637$ is close to the bound $J_0 L_{\rm bound}=9.996$, differing from it only by $\simeq 6.41 \%$. 
As for the speed of the transfer, the comparison is even more favorable, since the same QBE solution with periodic boundary conditions $J_0\,L=1.13031\,(N-1)$~\cite{stepanenko2025arxiv} is remarkably close to the obtained bound~\eqref{bound} with the asymptotic slopes differing by the minor $1.76 \%$.

Note that the bound Eq.~\eqref{bound} could be  slightly increased further by including more detailed information about the transport, approaching found optimal solution even closer.

\begin{figure*}[ht!]
    \centering
    \includegraphics[width=0.99\textwidth]{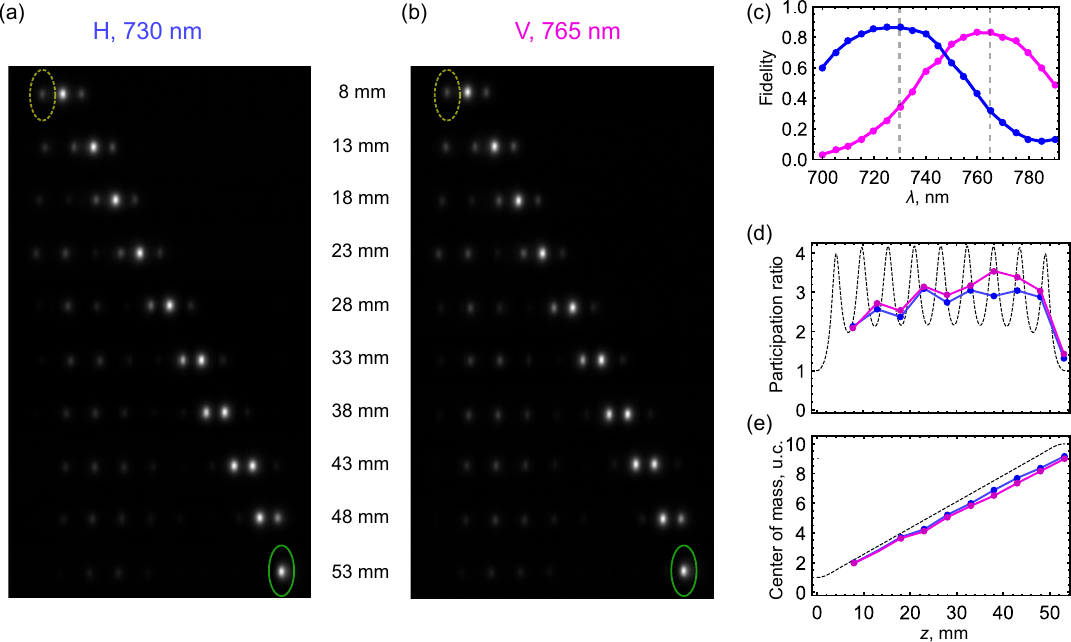}
    \caption{{\bf Experimental realization of optimal excitation transfer.}
    (a,b) Experimental profiles at representative lengths of transfer for the excitation (a) at $730$~nm, horizontal (H) polarization, and (b) at $765$~nm, vertical (V) polarization. The yellow dashed and green solid ellipses indicate the input and output waveguides, respectively. 
    (c) Experimental fidelity $F$ as a function of wavelength for horizontal (blue) and vertical (magenta) polarizations. 
    (d) Experimental participation ratio (PR) and (e) center of mass (CM) as functions of propagation distance for cases (a) (blue lines) and (b) (magenta lines), respectively. 
    Dashed lines show the results of 
    tight-binding theory. 
    }
    \label{fig:Fig2}
\end{figure*}

\section{Experimental results}

Next we probe light dynamics experimentally by fabricating a lattice of 10 waveguides, using a single-site laser input at the first waveguide  and performing a $z$-scan from 8~mm to 53~mm in 5~mm steps. 
To assess the wavelength dependence of the transfer, we excite the input site using a supercontinuum laser source scanning the wavelengths from 700~nm to 795~nm with 5 nm step. 
The output intensity collage is shown in Fig.~\ref{fig:Fig2}(a) for horizontal polarization when the electric field vector is  parallel to the axis of the lattice. We choose the representative wavelength 730~nm for horizontal polarization [Fig.~\ref{fig:Fig2}(a)] and 765~nm for the vertical polarization[Fig.~\ref{fig:Fig2}(b)]. 
At the design wavelength 730~nm, 
we observe that the excitation first slightly defocuses taking the form of a localized wavepacket, propagates through the lattice maintaining its shape, and then focuses back at the last site, 
consistent with both tight-binding and numerical BPM simulations in Fig.~\ref{fig:Fig1}(d,e).

To quantify the efficiency of the transport, 
we extract light intensity at each site
and 
calculate the fidelity as $ F = I_{10} (L) / \sum_{i=1}^{10} I_i(L) $, see Fig.~\ref{fig:Fig2}(c). 
Besides the high-fidelity transfer for horizontally polarized light at the design wavelength of $730$~nm, we observe a second, slightly lower and spectrally narrower fidelity maximum for vertically polarized input at a shifted wavelength of approximately $765$~nm. 
This signifies that the couplings in the lattice approach the theoretical values most closely for these two wavelengths.

The difference in the optimal wavelengths for horizontal and vertical polarizations can be attributed to slight birefringence of laser-written waveguides, which modifies the transverse confinement and wavelength-dependent evanescent coupling of the two fundamental polarizations. 
Our numerical calculations show that a weak polarization-dependent index contrast $\Delta n_V-\Delta n_H = 7.5\times10^{-5}$ 
corresponding to modal birefringence $|n_{\text{eff}, V} - n_{\text{eff}, H}|$ 
%refractive-index birefringence  $\Delta n_V-\Delta n_H=7.5\times10^{-5}$, 
of the order $2\times10^{-5}$, 
realistic for this platform~\cite{Pitsios2017Pol,Dyakonov2017Coupler}, 
is sufficient to approximately reproduce the coupling profile designed for the horizontal polarization at 730~nm using vertical polarization at 765~nm (see Supplementary Materials).

To further compare light propagation in experiment with the tight-binding predictions, we 
also extract participation ratio (PR) characterizing the degree of localization of the intensity distribution, 
as well as its center of mass (CM) position:
\begin{equation}
    \text{PR} = \frac{(\sum_n I_n)^2}{\sum_n I_n^2}\, , \quad \text{CM} = \frac{\sum_n n I_n}{\sum_n I_n}\, . 
\end{equation}

Due to the discrete nature of the lattice, the wave packet does not preserve its shape identically, but rather experiences a micromotion periodically increasing and decreasing its spread. This micromotion is partially seen in the experimental data as oscillations of the PR with the resolution limited by the finite number of $z$-scans, see Fig.~\ref{fig:Fig2}(d). 
At the full lattice length, PR sharply drops to near unity, confirming high localization of the output state in the last waveguide of the lattice. 
At the same time, 
the micromotion is not imprinted in the center of mass dynamics, which exhibits ballistic propagation at the entire length of the lattice, Fig.~\ref{fig:Fig2}(e).

\section{Comparison with other transfer protocols, quantum speed and non-adiabaticity measures}

To demonstrate the optimality of our solution, we compare it to the other known transport protocols, such as perfect state transfer~\cite{Christandl2004May,Roy2025Mar,Bellec2012Nov,Perez-Leija2013Jan,Chapman2016Apr}, 
stepwise switching~\cite{Throckmorton2020Jul}, 
%Petrosyan2010Apr
several accelerated-adiabatic protocols~\cite{GAC_2025,SUAD_2025,AdInf_2024,QMetr_2024,ACL_2025}, 
as well as lattice generalizations of CTAP~\cite{Longhi2019Apr,GAC_2025}. 

\begin{table*}[t]
\caption{Comparison of theoretical coupling resources for different state-transfer protocols. $F_s$ denotes site-to-site fidelity and $F_e$ edge-mode fidelity. The minimum value of the metric in each column is highlighted in bold.}
\label{table:protocol_resource_comparison}
\small
\setlength{\tabcolsep}{4pt}
\begin{ruledtabular}
\begin{tabular}{p{6.0cm}ccccc}
Protocol
& $N$
& Fidelity criterion
& $\mathcal{R}_{\text{int}}$ %$^{\rm th}$
& $\mathcal{R}_{\text{peak}}$ %^{\rm th}$
& $\mathcal{J}_{{\rm peak}}$ %^{\rm th}$
\\
\hline

Current optimal protocol
& 10 & $F_s = 1$
& \textbf{10.637} & \textbf{10.637} & 10.637
\\

Stepwise switching~\cite{Throckmorton2020Jul}
& 10 & $F_s=1$
& 14.137 & 14.137 & 14.137
\\

Perfect state transfer~\cite{Christandl2004May,Roy2025Mar,
Bellec2012Nov,Perez-Leija2013Jan,Chapman2016Apr} 
& 10 & $F_s=1$
& 20.177 & 20.177 & \textbf{7.854}
\\

Global adiabatic criteria (GAC)~\cite{GAC_2025}
& 9 & $F_s>0.90$
& 31.054 & 33.071 & 14.317
\\

Superadiabatic pumping (SUAD)~\cite{SUAD_2025}$^{a}$ 
& 8 & $F_s>0.90$
& 49.4 & 52.6 & 24.2
\\

Interface CTAP based on SSH chains~\cite{Longhi2019Apr}
& 11
& first $F_s>0.90$
& 54.789 & 67.195 & 22.917
\\

Adiabatic infimum~\cite{AdInf_2024}$^{b}$ 
& 8 & $F_e>0.90$
& 74.85 & 81.10 & 46.20
\\

Quantum-metric engineering~\cite{QMetr_2024}$^{c}$
& 8 & $F_e>0.90$
%& 10: 173.863 & 198.636 & 82.948
& 75.88 & 89.76 & 44.54
\\

Linear-ramp SSH pump$^{d}$ 
& 9 & $F_s>0.90$
& 77.687 & 95.719 & 47.860
\\

Cosine-ramp SSH pump~\cite{GAC_2025}$^{e}$
& 9 & $F_s>0.90$
& 127.250 & 147.992 & 73.996
\\

\end{tabular}
\end{ruledtabular}

\vspace{2pt}
\begin{minipage}{\textwidth}
\footnotesize
\justifying
$^{a}$Reconstructed from the SUAD reverse-engineering prescription and the $N=8$ control profiles of Ref.~\cite{SUAD_2025}. 
$^{b}$Reconstructed from the supplementary source data of Ref.~\cite{AdInf_2024}. 
$^{c}$Only nearest-neighbor couplings are included in the reported resource measures. Including next-nearest-neighbor couplings yields $\mathcal{R}_{\text{peak}}=95.02$ and $\mathcal{R}_{\text{int}}=82.08$, while $\mathcal{J}_{{\rm peak}}=44.54$ is unchanged. 
$^{d}$ Linear-ramp Su-Schrieffer-Heeger (SSH~\cite{Su1979Jun}) pump uses a single odd-site SSH lattice with dimerized couplings $J_{1,2}$ modulated according to $J_1 = J_{\rm max} s$, $J_2 = J_{\rm max} (1-s)$ with $s = z/L$. 
$^{e}$ Cosine-ramp SSH pump~\cite{GAC_2025} similarly uses the SSH lattice with coupling modulations $J_1(z)=(J_{\max} / 2)\left[1-\cos \left(\pi z / L\right)\right]$, 
$J_2(z)=(J_{\max} / 2)\left[1+\cos \left(\pi z / L\right)\right]$. 

\end{minipage}
\end{table*}

Assuming the lattice of $N$ waveguides of length $L$ which transfers an input excitation with the fidelity $F$, we construct the instantaneous quadratic coupling resource 
\begin{equation}
    \tilde{J}(z) = \sqrt{ \sum_{i=1}^{N-1} J_{i}^2(z)}\:. 
\end{equation}
It is straightforward to show that increasing all couplings in the lattice by $\gamma$ times shortens the propagation length by $\gamma$ times. It is natural to assign the same figure of merit to all such protocols related by the scaling transformation. Therefore, we introduce the integrated quadratic coupling resource
\begin{equation}\label{eq:Rint}
    \mathcal{R}_{\text{int}} = \int_{0}^{L} \tilde{J}(z)\, dz, 
\end{equation}
which is the dimensionless quantity dependent only on the type of the protocol and insensitive to the trivial scaling transformations. The smaller is the value of $\mathcal{R}_{\text{int}}$, the faster is the transfer. In this sense, $\mathcal{R}_{\text{int}}$ can be viewed as a properly normalized transfer time (or propagation length in the waveguide geometry). Generally, $\tilde{J}$ depends on $z$ and therefore we also evaluate a complementary metric 
\begin{equation}
    \mathcal{R}_{\text{peak}} = L \max_{z} \tilde{J}(z) . 
\end{equation}
By construction, $\mathcal{R}_{\text{peak}}\geq\mathcal{R}_{\text{int}}$ with inequality saturated simultaneously with the constraint Eq.~\eqref{eq:Constraint}.

The comparison of the known transfer protocols is presented in Table~\ref{table:protocol_resource_comparison} with the respective references listed in the first column. These transfer protocols were realized for the different lengths $N$ of the lattice, which is indicated in the second column. Note that the resource $\mathcal{R}_{\text{int}}$ is an increasing function of $N$, so that the transfer in 8 or 9 waveguide lattice requires smaller $\mathcal{R}_{\text{int}}$ compared to the 10-site structure.

All of the examples listed in Table~\ref{table:protocol_resource_comparison} assume the transfer with a high fidelity, which at least exceeds $F_0=0.9$. Depending on the type of the protocol, the target fidelity is defined either with respect to the localized single-site state $F_s$ or with respect to a more extended edge mode $F_e$. Explicit fidelity criteria are provided in the third column.

Inspecting the metric $\mathcal{R}_{\text{int}}$ (column 4 of Table~\ref{table:protocol_resource_comparison}), we observe that our approach provides $33\%$ improvement compared to the stepwise transfer and vastly, more than two times, outperforms the other transfer strategies by this metric. Such superior performance is not surprising as our protocol is intentionally constructed to minimize the quadratic coupling resource $\mathcal{R}_{\text{int}}$. Even more favorable comparison is observed for the resource $\mathcal{R}_{\text{peak}}$.

\begin{table*}[t]
\caption{Comparison of quantum-geometric and adiabaticity measures for the three representative $10$-site state-transfer protocols with unit fidelity. 
}
\label{table:protocol_resource_comparison2}
\small
\setlength{\tabcolsep}{4pt}
\begin{ruledtabular}
\begin{tabular}{p{5.1cm}cccccc}
Protocol
%& $N$
%& Fidelity criterion
& $L_{\rm FS}$
& $\overline{\mathcal N}_{\psi}$
& $\mathcal{R}_{\text{int}} %^{\rm th}
= L_{\rm FS} / \overline{\mathcal N}_{\psi}$
& $\overline{\eta}_{\psi}$
%& $\overline{\eta}_{\rm sec}$
\\
\hline

Perfect state transfer~\cite{Christandl2004May,Roy2025Mar,
Bellec2012Nov,Perez-Leija2013Jan,Chapman2016Apr}
& \textbf{4.712}
& 0.234
& 20.177
& 0
%& 0
\\

Current optimal protocol
& 8.858
& 0.833
& \textbf{10.637}
& \textbf{0.676} %0.473
%& 0.435
\\

Stepwise switching~\cite{Throckmorton2020Jul}
& 14.137
& \textbf{1.0}
& 14.137
& $\rightarrow$ 0  %$\mathrm{n.d.}$ %$^{d}$
%& $\infty$
\\

\end{tabular}
\end{ruledtabular}

\end{table*}

The optimality of the protocol naturally depends on the type of the constraint imposed on the system. To illustrate that dependence, we add to the comparison yet another metric: 
\begin{equation}\label{eq:MaxCoup}
    \mathcal{J}_{{\rm peak}} = L \max_{z, i} J_{i} (z), 
\end{equation}
which measures the maximal coupling in the lattice with a suitable normalization and is shown in the last column of Table~\ref{table:protocol_resource_comparison}.
As our protocol is not intended to minimize Eq.~\eqref{eq:MaxCoup}, it appears to be non-optimal by this metric, performing worse than perfect state transfer by $35\%$, but nevertheless outperforming all remaining transfer scenarios. On a side note, perfect state transfer is proved to be optimal  for the quadratic coupling resource $\mathcal{R}_{\text{int}}$ under the additional assumption of time-independent couplings~\cite{stepanenko2025arxiv}. This highlights that the type of the constraint largely affects the structure of the optimal control, while the additional constraints on the system substantially decrease the quantum speed limit.

It should be stressed that the choice of the quadratic constraint Eq.~\eqref{eq:Constraint} in our waveguide experiment is motivated by the two considerations: first, it provides a tractable optimization problem which could be interpreted in the geometric sense~\cite{Wang2015}. Second, it yields smooth controls. If the metric $ \mathcal{J}_{{\rm peak}}$ is minimized instead, one has to deal with the inequality-type constraints~\cite{Wakamura2020Jul,Jameson2023Nov} leading to the protocols with the abrupt switching of the couplings. The latter are impractical as they require strong waveguide bending.

Table~\ref{table:protocol_resource_comparison} compares just a single characteristic of control protocols~-- the transfer time normalized in one or another way. To provide a more detailed and intuitive picture of various control strategies, we introduce several geometric measures.

We depict the states of a system as points in the projective Hilbert space, where the global phase of the wave function is irrelevant. In this representation, the stationary states correspond to the fixed points which do not move, while the evolution of the non-stationary state defines a curve in the projective space. The speed with which the system moves along that curve is given by the Fubini-Study speed $v_{\rm FS}(z)$~\cite{Anandan1990}, which we use to define the dimensionless speed 
\begin{equation}
\mathcal N_\psi(z)
=
\frac{\sqrt{ \langle H^2(z)\rangle_\psi - \langle H(z)\rangle^2_\psi }}{\tilde{J}(z)}
=
\frac{v_{\rm FS}(z)}{\tilde{J}(z)}. 
\label{N_psi}
\end{equation}
It could be shown that for the nearest-neighbor-coupled Hamiltonians $\mathcal N _\psi$ is bound by the inequalities $ 0\leq\mathcal N_{\psi}\leq 1 $ (see Supplementary Materials). Hence, $\mathcal N_{\psi}$ can be qualitatively interpreted as an instantaneous quantum speed utilization, measuring how much of the available coupling resource $\tilde{J}(z)$ translates into the motion of the state in the projective Hilbert space. 

As $\mathcal N_{\psi}$ generally depends on the propagation coordinate $z$, it is convenient to introduce an average quantity
\begin{equation}
\overline{\mathcal N}_{\psi}
=
\frac{
\int_0^L \tilde{J}(z)\mathcal N_\psi(z)\,dz
}{
\int_0^L \tilde{J}(z)\,dz
}
=
\frac{L_{\rm FS}}{\mathcal R_{\rm int}} , 
\label{eq:NEaverage_main}
\end{equation}
%\int_0^L \tilde{J}(z)\mathcal N_E(z)\,dz = 
where 
\begin{equation}
    L_{\rm FS} = \int_0^L v_{\rm FS}(z)\,dz
\end{equation} 
is the Fubini-Study distance between the states of a quantum system.

The above characteristics allow us to draw the geometric analogy between the temporal evolution of a quantum system and  mechanical motion of the material point between the two prescribed points: $L_{\rm FS}$ is the path length, $\overline{\mathcal N}_{\psi}$ is the average speed, while $\mathcal{R}_{\text{int}}$ is the transfer time. The above quantities are related to each other in a simple way, Eq.~\eqref{eq:NEaverage_main}.

\begin{figure*}[ht!]
    \centering
    \includegraphics[width=0.95\textwidth]{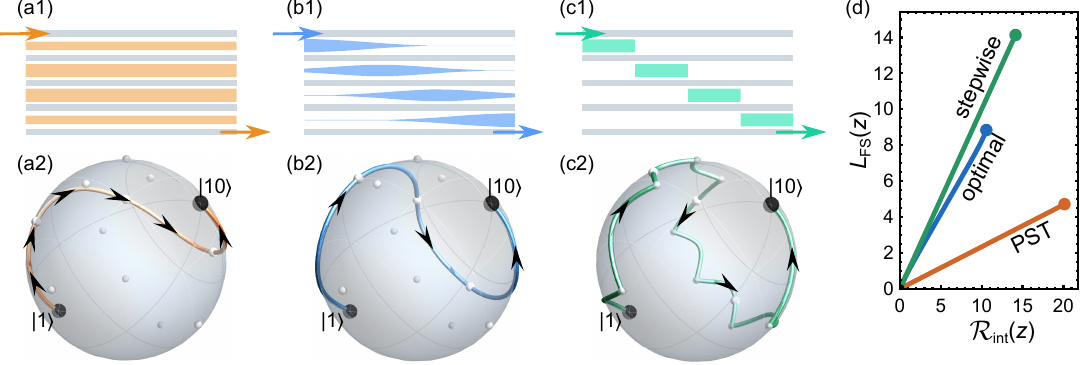}
    \caption{
    {\bf Geometric interpretation and comparison of the three transfer protocols.}
    (a1-c1) Schematic of the three representative transfer protocols, where gray color represents waveguides, colored regions depict the couplings, width encodes the magnitude of the coupling: 
    (a1)~Perfect state transfer~\cite{Christandl2004May,Roy2025Mar,
    Bellec2012Nov,Perez-Leija2013Jan,Chapman2016Apr}, 
    (b1)~current optimal protocol, 
    and 
    (c1)~stepwise-switching protocol~\cite{Throckmorton2020Jul}. 
    %Petrosyan2010Apr
    (a2-c2) Effective representation of the trajectories in projective Hilbert space 
    for the 10-site lattice 
    on the three-dimensional sphere 
    obtained through the multidimensional-scaling embedding of the Fubini–Study distances 
    (see Methods). 
    Two large black points correspond to the initial (input, $| 1 \rangle$) and final (output, $| 10 \rangle$) states, respectively. Small gray points mark the other single-waveguide states; larger gray points divide the trajectory into four sections corresponding to equal real-space propagation lengths. 
    %Three-dimensional multidimensional-scaling embedding of the Fubini–Study distances, subsequently projected onto a sphere for visualization 
    (d)~Trajectories $L_{\rm FS} (z) [ \mathcal{R}_{\text{int}}(z) ]$ for the three protocols; the instantaneous slope corresponds to the quantum-speed utilization $N_\psi(z)$. Our optimal protocol minimizes $\mathcal{R}_{\text{int}}(L)$. 
    }
    \label{fig:Fig3}
\end{figure*}

We compare the three representative examples: perfect state transfer, our optimal control and stepwise switching by these geometric metrics in Table~\ref{table:protocol_resource_comparison2}. We observe that perfect state transfer features the minimal $L_{\rm FS}$, i.e. it steers the system along the shortest path in the projective Hilbert space. However, the win in the distance is compensated by the small speed $\overline{\mathcal N}_{\psi}$, which  only utilizes $23\%$ of the available resource. As a result of small speed, the transfer time $\mathcal{R}_{\text{int}}$ is the largest among the three protocols.

A different route is taken by the stepwise switching. This protocol takes the longest path $L_{\rm FS}$, but the speed of the transfer reaches the upper limit $\overline{\mathcal{N}}_{\psi}=1$. As a result, this strategy is faster than the perfect transfer, outperforming it by the metric $\mathcal{R}_{\text{int}}$.

Finally, our strategy features an intermediate values of the path length $L_{\rm FS}$ and the speed $\overline{\mathcal{N}}_{\psi}$. By finding a proper balance between the requirements of the minimal path length and maximal speed, it yields the minimal propagation time $\mathcal{R}_{\text{int}}$, which is exactly the goal of our optimization.

Interestingly, the above geometric intuition can be further visualized using a common multidimensional-scaling embedding  with the subsequent spherical projection ~\cite{Gower1966,deLeeuwMair2009} (see Methods for details). We examine the same three representative protocols illustrated in Fig.~\ref{fig:Fig3}(a1-c1). The calculated trajectories in the projective Hilbert space connecting the prescribed initial and final states are presented in Fig.~\ref{fig:Fig3}(a2-c2). The trajectories clearly have the different length, but the fastest path is not necessarily the shortest one, as illustrated in Fig.~\ref{fig:Fig3}(d). While the multidimensional-scaling embedding provides a qualitative visualization of the trajectory topologies, the quantitative metrics $L_{\rm FS}$, $\overline{\mathcal N}_\psi$ and $\mathcal{R}_{\rm int}$ are computed in the original Hilbert space without additional approximations.

While the geometric quantities $L_{\rm FS}$, $\overline{\mathcal{N}}_\psi$ and $\mathcal{R}_{\text{int}}$ establish a convenient parallel with the mechanical motion, this analogy is incomplete. Contrary to the material point with no internal structure, quantum systems possess multiple degrees of freedom encoded, in particular, in the discrete energy spectrum. An important characteristic is the adiabaticity of the protocol, i.e. extent to which the quantum state follows a single or several instantaneous eigenstates of the system without making quantum transitions. 

Though the issue of adiabatic quantum dynamics has been extensively studied in the literature, here we introduce a distinct non-adiabaticity measure $\eta_\psi$ tailored for optimal control purposes. By construction, this is a scalar gauge-invariant quantity, which tends to zero in the adiabatic limit and depends on the specific quantum state $\ket{\psi}$ whose evolution is examined. To derive the non-adiabaticity measure, we compare the exact Schr\"odinger dynamics after infinitesimal propagation $dz$ written in the instantaneous eigenbasis $|n\rangle$, $|\psi(z + dz)\rangle
=
\sum_n c_n(z + dz)|n(z + dz)\rangle$ with the locally adiabatic continuation 
\begin{equation}
\begin{split}
|\psi_{\rm ad}(z+dz;z)\rangle
\\=
\sum_n
c_n(z)
e^{-ik_n(z)dz}
e^{-\langle n|\partial_z n\rangle dz}
|n(z+dz)\rangle, 
\label{eq:local_ad_ref}
\end{split}
\end{equation}
where 
$k_n$ are the instantaneous propagation constants of the collective array modes and $c_n(z)$ are the superposition coefficients. %the term 
The geometric contribution to the propagation phase $e^{-\langle n|\partial_z n\rangle dz}$ in Eq.~\eqref{eq:local_ad_ref} arises due to the effect of Berry phases and guarantees invariance under the gauge transformation of the eigenstates
$
|n(z)\rangle
\rightarrow
e^{i\chi_n(z)}|n(z)\rangle
$. 

Next we expand the difference $|\delta\psi\rangle
\equiv
|\psi(z+dz)\rangle
-
|\psi_{\rm ad}(z+dz;z)\rangle$ to the first order in $dz$ and project out the part parallel to $|\psi(z)\rangle$, which only contributes to the phase accumulation:
\begin{equation*}
|\delta\psi_\perp\rangle
=
(1-|\psi\rangle\langle\psi|)|\delta\psi\rangle\:.
\end{equation*}

The non-adiabaticity $\eta_{\psi}$ of the protocol is then defined as
\begin{equation}
    \eta^2_\psi(z) \tilde{J}^2 
    =
    \lim_{dz\rightarrow0}
    \frac{
    \langle \delta\psi_\perp|\delta\psi_\perp\rangle
    }{dz^2}
    =
    \lim_{dz\rightarrow0}
    \frac{
    \langle\delta\psi|\delta\psi\rangle
    -
    |\langle\delta\psi|\psi\rangle|^2
    }{dz^2}. 
\end{equation}
Straightforward calculation yields a state-dependent non-adiabaticity measure similar in form to Eq.~\eqref{N_psi}: 
\begin{equation}
\eta_\psi(z)
=
\frac{
\sqrt{\langle H_{\rm CD}^2\rangle_\psi 
- 
\langle H_{\rm CD}\rangle_\psi^2 } 
}{
\tilde{J} 
}
=
\frac{v^{\rm (rel)}_{\rm FS}(z)}{\tilde{J}(z)}
, 
\label{eq:etapsidef_main}
\end{equation}
where $H_{\rm CD}(z) = i\sum_n
\left(
|\partial_z n\rangle\langle n|
-
\langle n|\partial_z n\rangle
|n\rangle\langle n|
\right)$ is the counterdiabatic Hamiltonian~\cite{Berry2009Aug}, and 
$v^{\rm (rel)}_{\rm FS} (z)$ is the Fubini--Study speed in the adiabatically co-moving frame~\cite{Suzuki2020Jul} (see Supplementary Materials for details). 
Qualitatively, $\eta_\psi(z)$ measures the instantaneous tendency of the actual evolution to depart, as a projective quantum state, from %ideal 
adiabatic evolution. 
The same characteristic $\eta_\psi$ could be expressed through the instantaneous eigenstates $|n\rangle$ of the Hamiltonian as 
\begin{equation}
    \eta_\psi \tilde{J} 
    =
    \sqrt{
    \sum_m
    \left|
    \sum_{n\neq m}
    c_n \langle m| \partial_z n\rangle
    \right|^2 
    - 
    \left|
    \sum_{m, n\neq m} 
    %\sum_{}
    c_m^* c_n \langle m| \partial_z n\rangle
    \right|^2 
    } 
    , 
\end{equation}
where 
$ \langle m| \partial_z n\rangle = \langle m|\partial_z H|n\rangle / ( k_n-k_m )$. 
To compare the protocols we use the dimensionless average non-adiabaticity
\begin{equation}
\overline{\eta}_{\psi} %, \rm sec}
= 
\frac{
\int_0^L \tilde{J}(z) \eta_\psi (z)\,dz
}{
\int_0^L \tilde{J}(z)\,dz
}
=
\frac{L_{\rm FS}^{\rm (rel)}}{\mathcal R_{\rm int}}
, 
\label{eq:etaaverage}
\end{equation}
where the \textit{adiabatic-frame} projective length reads $ L_{\rm FS}^{\rm (rel)} = 
\int_0^L
v^{\rm (rel)}_{\rm FS}(z) %, \rm sec
\,dz$. 
Note also that $\overline{\eta}_{\psi}$ is invariant under global rescaling $H \rightarrow \gamma H$, $L\rightarrow \gamma^{-1}\, L$. 

Table~\ref{table:protocol_resource_comparison2} shows the calculated non-adiabaticity $\overline{\eta}_{\psi}$ for the same three representative protocols. Perfect transfer is fully adiabatic as the couplings do not change with $z$. What is less intuitive, the stepwise switching is perfectly adiabatic as well, even though the couplings change instantly. However, at the time of abrupt switching $t_s$ $H_{\rm CD} \ket{\psi(t_{s})} = 0$ and thus the state's instantaneous-eigenbasis superposition coefficients are preserved even though the eigenstates themselves change substantially (see Supplementary Materials). In contrast, our optimal protocol is markedly non-adiabatic, which conceptually distinguishes it from both of the above examples.

\section{Discussion and conclusions}

Using the mathematical mapping between the Schr{\"o}dinger equation and paraxial wave equation, we harness photonic lattices as a highly controllable room-temperature platform for testing quantum optimal control theories and quantum speed limits. 

The transfer strategy experimentally realized in this work provides, to the best of our knowledge, the first protocol closely approaching the quantum speed limit in the nearest-neighbor-coupled lattice with the modulated $z$-dependent couplings. 

Compared to the other known protocols, it transfers the input photonic state at the minimal possible propagation distance under the quadratic constraint on the couplings. From the geometric perspective, this performance is achieved by efficiently utilizing the available quantum speed and traversing a moderate-length path in the projective Hilbert space. The constructed protocol is inherently non-adiabatic and the field distribution at each moment of time occupies several instantaneous eigenstates simultaneously.

While our theoretical tight-binding protocol promises maximal fidelity of the transport, the experimental fidelity is mainly limited by the waveguide curvature effects, which impose  additional propagation losses. The resulting fidelity could be improved by incorporating an additional curvature penalty into the QBE cost functional. However, such additional constraint will increase the transfer length.

Our approach could be generalized to the continuously-coupled waveguide alternatives to MZI-mesh architectures including  longitudinally sectioned programmable waveguide arrays~\cite{Yang2026Jul,Yang2024Jan,Yang2025Feb}. In this case, one can achieve the minimal possible footprint of the structure for the given functionality and prescribed output fidelity. The same technique could be extended towards resource-optimal unitaries, paving a way to the efficient optical computing and processing of optical information.

\begin{acknowledgments}
Numerical design of the waveguide lattice was supported by the Russian Science Foundation, grant No.~25-42-10012. Numerical analysis of the protocol non-adiabaticity was supported by Priority 2030 Federal Academic Leadership Program. The authors acknowledge support from FONDECYT Grant No. 1231313 and the Millennium Science Initiative Program ICN17\_012.
\end{acknowledgments}

\section*{Data availability}
The data that support the findings of this study are available within the article main text and Supplementary Materials. Other supporting data are available from the corresponding author upon reasonable request.

\section*{Competing interests}
The authors declare no competing interests.

% -------------------------------------------------
% Appendices
% -------------------------------------------------
%\appendix
%\section{}

% -------------------------------------------------
% Bibliography
% -------------------------------------------------

\bibliography{ref.bib}

%\newpage 

\section*{METHODS}

\subsection{Quantum brachistochrone equations}

To find the optimal protocol transferring an initially localized excitation in the waveguide lattice at the minimal possible propagation length, we employ quantum brachistochrone technique~\cite{Carlini2006,Wang2015,Yang2022,Malikis2024,Wang2021,Lam2021Feb, Stepanenko2025,stepanenko2025arxiv}.

Note that changing proportionally all elements of the Hamiltonian as $\hat H\rightarrow \gamma\,\hat H$  trivially rescales the propagation length as $L\rightarrow \gamma^{-1}\, L$, providing an equivalent transfer protocol. Therefore, without loss of generality we set the normalized length of the lattice $L=1$, minimizing the coupling resource $J_0$. The cost functional achieving that goal reads
\begin{equation}\label{eq:Cost}
    S = \int_0^L\Tr(\hat{H}^2/2 + \hat{H}\hat{D} + \hat{R}(\partial_z\hat{\rho} + i[\hat{H},\hat{\rho}]))\,dz\;.
\end{equation}
Here, the first term $1/2\,\Tr\,\hat{H}^2=\sum_{i=1}^{N-1} J_i^2 (z) = J_0^2$ is the coupling resource, which we aim to minimize. Note that if $\Tr\,\hat{H}^2$ is not constant with $z$, it could be rescaled to saturate the inequality $\sum_{i=1}^{N-1} J_i^2 (z) \leq J_0^2$, which speeds up the evolution.

In the second term, $\hat{D} =\sum_k\,\lambda_k\hat{D}_k$, where $\lambda_k$ are unknown time-dependent Lagrange multipliers and $\hat{D}_k$ is the set of matrices which cannot enter the Hamiltonian in this setting due to physical constraints, e.g. complex-valued couplings or interaction of the distant waveguides.

Finally, the last term with Hermitian Lagrange multiplier matrix $\hat{R}$ imposes unitary evolution on the mutual coherence matrix $\hat{\rho}=\ket{\psi}\bra{\psi}$,
where vector $\ket{\psi(z)}$ contains complex amplitudes of the fields in the waveguides of the lattice
at a given propagation coordinate $z$.

The variation with respect to $\hat{R}$, $\hat{\rho}$, $\lambda_k$ and $\hat{H}$ yields the equations of motion
\begin{eqnarray}
    \label{eq:m1}    &\partial_z\hat{\rho}+i[\hat{H},\hat{\rho}] = 0\;,\\
    \label{eq:m2}
    &\partial_z\hat{R}+i[\hat{H},\hat{R}] = 0\;,\\
    \label{eq:m3}
    &\Tr(\hat{H}\hat{D}_k) = 0\;,\\
    \label{eq:m4}
    & \hat{\mathcal{L}}\equiv i[\hat{R},\hat{\rho}]=\hat{H} + \hat{D}\;.
\end{eqnarray}
The Hamiltonian of the lattice is presented as $\hat{H} = \sqrt{2}\,\sum_m J_m(z)\hat{A}_m$, where 
\begin{equation*}
 \hat{A}_m=(\ket{m+1}\bra{m}+\ket{m}\bra{m+1})/\sqrt{2}   
\end{equation*}
describes the interaction of the nearest-neighbor waveguides and has the normalization $\Tr\,\hat{A}_m^2=1$. 
As $\hat{\rho}=\ket{\psi}\bra{\psi}$, the problem simplifies further and Eq.~\eqref{eq:m4} ensures that the operator $\hat{\mathcal{L}}$ takes the form
\begin{equation}
\hat{\mathcal{L}}= L_0(\ket{\phi}\bra{\psi} + \ket{\psi}\bra{\phi})\:,   
\end{equation}
where $\pm L_0$ are the eigenvalues of the Lax operator $\hat{\mathcal{L}}$, $i\hat{R}\,\ket{\psi}=L_0\,\ket{\phi}$, $\left<\phi|\phi\right>=1$ and vector $\ket{\phi}$ is the co-state, 
i.e. the auxiliary vector entering optimal control equations.

Due to Eqs.~\eqref{eq:m1}, \eqref{eq:m2} the operator $\hat{\mathcal{L}}$ evolves as
\begin{equation}
\partial_z\hat{\mathcal{L}}+i[\hat{H},\mop{L}]=0\:,
\end{equation}
forming the Lax pair with $\hat{H}$. This guarantees that the eigenvalues $\pm L_0$ of the Lax operator $\mop{L}$ are constant with $z$. The couplings are obtained as the projection of Eq.~\eqref{eq:m4} onto $\hat{A}_m$:
\begin{equation} \label{eq:coupling}
\begin{split}
    J_m(z) =\frac{1}{\sqrt{2}}\, \Tr(\hat{\mathcal{L}}\,\hat{A}_m)=\\
    L_0\,\text{Re}\,\left(\psi_m^*\phi_{m+1} + \psi_{m+1}^*\phi_{m}\right)\:.
\end{split}
\end{equation}
In turn, the state and co-state satisfy the standard Schr{\"o}dinger equation, yielding the boundary value problem
\begin{eqnarray}
    &i\,\partial_z\psi_m = J_m\psi_{m+1} + J_{m-1}\psi_{m-1}\;, \label{eqm1}\\
    &i\,\partial_z\phi_m = J_m\phi_{m+1} + J_{m-1}\phi_{m-1}\;, \label{eqm2}\\
    &\ket{\psi(0)} = \ket{\psi_i}\;,\;\; \text{and} \;\; \ket{\psi(L)} = e^{i\alpha}\,\ket{\psi_f}\:,\label{eqm3}
\end{eqnarray}
where $\ket{\psi_i}$ and $\ket{\psi_f}$ are the predefined initial and final states with the unknown global phase $\alpha$.

Solution to Eqs.~\eqref{eq:coupling}-\eqref{eqm3} for $L=1$ provides a local minimum of the coupling resource subject to the constraint Eq.~\eqref{eq:Constraint}. 
This problem can be solved by the shooting method and, after appropriate rescaling of the length and couplings according to the experimental maximum coupling $J_{\rm max}^{\rm exp} = 2.0$ rad$/$cm, leads to the numerical coupling profiles shown in Fig.~1(b).

\subsection{Fabrication details and couplings extraction}

Using the femtosecond laser writing technique, we fabricate waveguides in a 70 mm long borosilicate glass wafer by tightly focusing the laser pulses inside the sample while translating it with an Aerotech piezoelectric XYZ positioning stage. 
We fabricate several dimer structures using a laser power of 89.3 mW and a translation speed of 3 mm/s. First, we determine the experimental coupling constant $J_\text{exp}$ as a function of the waveguide separation distance $dx$. To reduce the experimental uncertainty, we additionally fabricate a set of $z$-scan dimers with propagation lengths ranging from 1 mm to 11 mm. Single-site excitation was achieved using a 730 nm solid-state laser beam horizontally polarized and focused with a $10\times$ objective. The coupling constant was then obtained by fitting the measured power oscillations to the standard relation $I_2(z)=I_0\sin^2(Jz)$. From this analysis, we determine the maximum experimental coupling, corresponding to the minimum separation distance of $dx=15\,\mu\mathrm{m}$ 
as $J^\text{max}_\text{exp} = \left(2.09 \pm 0.02\right)\,\mathrm{cm}^{-1}$.

\subsection{Effective representation of Hilbert-space trajectories via multidimensional-scaling embedding of the Fubini–Study distances} 
%, subsequently projected onto a sphere for visualization %} 

To visualize different state-transfer protocols in a common geometric representation, we employ multidimensional scaling (MDS) of the Fubini--Study distances between quantum states. We sample normalized states $|\psi_a\rangle$ along the trajectories collectively in the three protocols, together with the localized single-waveguide basis states $|n\rangle$, and construct a single matrix of pairwise distances
\begin{equation}
D_{ab}=\arccos|\langle\psi_a|\psi_b\rangle|,
\end{equation}
which do not depend on the overall phases of the states and represent geodesic distances in the projective Hilbert space~\cite{Anandan1990}.

We then apply classical MDS \cite{Gower1966}. For $M$ sampled states, the double-centered matrix
\begin{equation}
B=-\frac{1}{2}CD^{\circ 2}C,\qquad
C=I-\frac{1}{M}\mathbf{1}\mathbf{1}^{T},
\end{equation}
where $D^{\circ 2}$ denotes elementwise squaring, provides an approximate Euclidean Gram matrix. 
The three largest positive eigenvalues $\lambda_k$ and their corresponding eigenvectors $v_k^a$ yield three-dimensional coordinates $ \mathbf{r}_a = \left( \sqrt{\lambda_1} \, v_1^a , \sqrt{\lambda_2} \, v_2^a , \sqrt{\lambda_3} \, v_3^a \right) $, 
where $ \lambda_1\geq\lambda_2\geq\lambda_3>0 $, and $v_k^a$ is the $a$-th component of the $k$-th normalized eigenvector. 
These coordinates are subsequently refined by minimizing the discrepancy between Euclidean and Fubini–Study distances, 
\begin{equation}
\sum_{a<b}\left(
|\mathbf r_a-\mathbf r_b|-D_{ab}
\right)^2 
, 
\end{equation}
using the SMACOF algorithm~\cite{deLeeuwMair2009}.

For the $N=10$ system, we use 127 equally spaced points along each of the three trajectories, together with the 10 localized basis states, giving $M=391$ states in total. After 100 SMACOF iterations, the relative distance error of the three-dimensional embedding is 
\begin{equation}
\sigma_{\mathrm{3D}}=
\sqrt{\frac{\sum_{a<b}
(|\mathbf r_a-\mathbf r_b|-D_{ab})^2}
{\sum_{a<b}D_{ab}^2}}
\simeq 0.132.
\end{equation}

For visualization, the resulting three-dimensional trajectories are radially projected onto a common sphere:
\begin{equation}
\mathbf s_a=\mathbf c+
R\frac{\mathbf r_a-\mathbf c}{|\mathbf r_a-\mathbf c|},
\end{equation}
where $\mathbf c$ is the midpoint between the embedded initial and final states, placing them at opposite poles. 
The sphere radius is set to $R=1/2$, consistent with the Fubini–Study metric of the Bloch sphere for the two-level system, and ensuring that the spherical geodesic distance between the antipodal initial and final states equals their exact quantum distance, $ \pi/2 $. 
The radial projection increases the corresponding error, evaluated
using spherical geodesic distances, to
$\sigma_{\mathrm{sph}}\simeq 0.454$. Therefore, the obtained  figures should be interpreted in the qualitative sense, but not as exact quantitative predictions. 

We additionally assess the local metric distortion by comparing spherical geodesic distances $\delta_i^{\rm sph}$ between consecutive points along the corresponding trajectories with the corresponding Fubini--Study distances $\delta_i^{\rm FS}$. The relative errors, $\epsilon_{\rm loc} = [\sum_i(\delta_i^{\rm sph}-\delta_i^{\rm FS})^2/
\sum_i(\delta_i^{\rm FS})^2]^{1/2}$, are $0.502$, $0.646$, and $0.681$ for PST, optimal, and stepwise-switching protocols, respectively. After rescaling each spherical trajectory to match its path length $L_{\rm FS}$, the corresponding errors decrease to $0.139$, $0.197$, and $0.294$. Thus, the spherical representation provides a qualitative visualization of the trajectories. The projective lengths and quantum speed are evaluated in the original Hilbert space and do not contain any approximations (see Fig.~3(d) and Table~II in the main text).

\end{document}

\title{Supplementary Materials: \\ Reaching quantum speed limit in a photonic lattice}

\author{Eris Rom\'an-Cort\'es}
\altaffiliation{These authors contributed equally to this work}
\affiliation{\DFI}
\affiliation{\MIRO}

\author{Maxim Mazanov}
\altaffiliation{These authors contributed equally to this work}
\affiliation{\ITMO}

\author{Andrei A.~Stepanenko}
\affiliation{London Institute for Mathematical Sciences, Royal Institution, London, UK}
\affiliation{\ITMO}

\author{Lucas~Hern\'andez-Pranzini}
\affiliation{\DFI}
\affiliation{\MIRO}

\author{Rodrigo A. Vicencio}
\email{rvicencio@uchile.cl}
\affiliation{\DFI}
\affiliation{\MIRO}

\author{Maxim A. Gorlach}
\email{m.gorlach@metalab.ifmo.ru}
\affiliation{\ITMO}

\maketitle

\onecolumngrid

\setcounter{equation}{0}
\setcounter{figure}{0}
\setcounter{table}{0}
\setcounter{page}{1}
\makeatletter
\renewcommand{\theequation}{S\arabic{equation}}
\renewcommand{\thefigure}{S\arabic{figure}}
\renewcommand{\bibnumfmt}[1]{[S#1]}
\renewcommand{\citenumfont}[1]{S#1}

\tableofcontents

\section{I. Waveguide geometry derived from quantum brachistochrone equations}

To obtain the profiles of the waveguides $x_i (z)$ for the experimental design, 
we first numerically obtain the solution of the quantum brachistochrone equations $J_i^{\rm th}(s)$ for $s \in [0,1]$ assuming the normalized length $L = 1$ and maximal coupling $J^{\rm th}_{\rm max} = \mathcal{J}_{{\rm peak}} \simeq 10.637$, as described in the Methods section. 
Next, we fix the maximal experimental coupling as $J^{\rm exp}_{\rm max} = 2.0$ rad$/$cm, such that the rescaling coefficient is $\alpha = J^{\rm exp}_{\rm max} / J^{\rm th}_{\rm max} \simeq 0.188$ rad$/$cm and the physical coupling dependencies read $J^{\rm exp}(z) = \alpha J_i^{\rm th}(\alpha z)$. 

Finally, knowing the experimentally fitted distance-coupling relation $J = \gamma e^{-\kappa \, dx}$, we calculate the corresponding physical inter-waveguide distances as 
\begin{equation}
\label{curves_with_smoothing}
    dx_i (z) 
    = 
    \frac{1}{\kappa} \log \left[  
    \frac{\gamma}{
    \alpha \left(
    J_i^{\rm th}(\alpha z)
    +
    \delta_J \left( 1 - \tanh \left[ \frac{2 J_i^{\rm th}(\alpha z)}{w_{\rm smooth}} \right] \right)
    \right)
    }
    \right] 
    , 
\end{equation}
where we choose $\delta_J = 2.0$ and $w_{\rm smooth} = 4.0$ as parameters for smoothing the waveguide axis trajectories. By construction, the smoothing of the waveguide trajectories in Eq.~\eqref{curves_with_smoothing} changes predominantly the regions with small couplings and hence leaves the fidelity of the protocol practically unchanged. At the same time, the bends of the designed waveguides are substantially reduced.

The smoothing procedure modifies the ideal coupling profile, yielding $ R_{\mathrm{peak}}\simeq12.05 $ 
and 
$ 
R_{\mathrm{int}}\simeq11.76 $ 
for the parameters used in the experimental design, compared with $
R_{\mathrm{peak}}=R_{\mathrm{int}}=10.637 $ 
for the ideal tight-binding protocol. We note that the theoretical quantum-speed-limit comparison refers to the latter, while the smoothed profile accounts for practical constraints of the waveguide geometry.

\section{II. Bounds on transfer length}

\subsection{A. Simple (center-of-mass) bound on the transfer length}

We introduce the position operator
\begin{equation}
    \hat X=\sum_{m=1}^{N}m\ket{m}\bra{m}
\end{equation}
and consider the tight-binding Hamiltonian with the nearest-neighbor couplings
\begin{equation}
    \hat H=
    \sum_{m=1}^{N-1}
    J_m
    \left(
    \ket{m}\bra{m+1}
    +
    \ket{m+1}\bra{m}
    \right),
    \qquad
    \sum_{m=1}^{N-1}J_m^2=J_0^2 .
\end{equation}
For the Schr\"odinger evolution
$i\partial_z\ket{\psi}=\hat H\ket{\psi}$,
\begin{equation}
    \partial_z\langle\hat X\rangle
    =
    i\langle[\hat H,\hat X]\rangle .
\end{equation}
Using
$[\ket{m}\bra{m+1},\hat X]=\ket{m}\bra{m+1}$
and
$[\ket{m+1}\bra{m},\hat X]=-\ket{m+1}\bra{m}$,
we obtain
\begin{equation}
    \partial_z\langle\hat X\rangle
    =
    -2\sum_{m=1}^{N-1}
    J_m\,\mathrm{Im}\!\left(\psi_m^*\psi_{m+1}\right).
\end{equation}
Hence, denoting $p_m=|\psi_m|^2$ and applying the 
triangle inequality and 
Cauchy--Schwarz inequality,
\begin{eqnarray}
    \left|\partial_z\langle\hat X\rangle\right|
    &\le&
    2\sum_{m=1}^{N-1} |J_m|
    \left|\operatorname{Im}(\psi_m^*\psi_{m+1})\right|
    \le 
    2\sum_{m=1}^{N-1} |J_m||\psi_m||\psi_{m+1}|
    =2\sum_{m=1}^{N-1} |J_m|\sqrt{p_mp_{m+1}}
    \le
    \nonumber \\
    &\le&
    2\sqrt{\sum_{m=1}^{N-1} J_m^2}
    \sqrt{\sum_{m=1}^{N-1} p_mp_{m+1}}
    =
    2J_0
    \sqrt{\sum_{m=1}^{N-1}p_mp_{m+1}} .
\end{eqnarray}
The latter sum is bounded as
\begin{equation}
    \sum_{m=1}^{N-1}p_mp_{m+1}
    \le
    \left(\sum_{m\ {\rm odd}}p_m\right)
    \left(\sum_{m\ {\rm even}}p_m\right)
    \le \frac14 ,
\end{equation}
where we used $\sum_m p_m=1$. Therefore,
\begin{equation}
    \left|\partial_z\langle\hat X\rangle\right|
    \le J_0 .
\end{equation}
Perfect transfer $\ket{1}\rightarrow\ket{N}$ changes
$\langle\hat X\rangle$ by $N-1$, so that
\begin{equation}
    N-1
    \le
    \int_0^L
    \left|\partial_z\langle\hat X\rangle\right|dz
    \le
    J_0L .
\end{equation}
Thus any protocol which transfers the state with the maximal fidelity and having fixed
$\sum_m J_m^2=J_0^2$ obeys the inequality
\begin{equation}\label{eq:BoundSimple}
    J_0L\ge N-1.
\end{equation}

\subsection{B. Sharpened (cumulative-cut inequality) bounds on the transfer length}

To sharpen the inequality Eq.~\eqref{eq:BoundSimple}, we define $P_m=\sum_{n=1}^{m}p_n$ and
$f(P)=2\arcsin\sqrt{P}/\pi$. Next we introduce the sum
$F=\sum_{m=1}^{N-1}f(P_m)$. Unit-fidelity transfer gives
$F(0)=N-1$ and $F(L)=0$. Since
$\partial_zP_m=-2J_m\,\mathrm{Im}(\psi_m^*\psi_{m+1})$ and
$f'(P)=1/[\pi\sqrt{P(1-P)}]$, one obtains
\begin{equation}
|\partial_zF|
\le
\frac{2J_0}{\pi}
\left[
\sum_{m=1}^{N-1}
\frac{p_mp_{m+1}}{P_m(1-P_m)}
\right]^{1/2}.
\end{equation}
Furthermore,
\begin{equation}
\sum_m\frac{p_mp_{m+1}}{P_m(1-P_m)}
=
\sum_m p_mp_{m+1}
\left(\frac1{P_m}+\frac1{1-P_m}\right)
\le
\sum_m p_{m+1}+\sum_m p_m
\le 2 ,
\end{equation}
because $p_m\le P_m$ and $p_{m+1}\le1-P_m$. Hence 
$|\partial_zF|\le2\sqrt2J_0/\pi$, 
and therefore 
\begin{equation}
J_0L\ge\frac{\pi}{2\sqrt2}(N-1)
\simeq 1.11072\,(N-1).
\end{equation}

At the same time, our optimal solution in the lattice closed into ring with antiperiodic boundary conditions features the scaling~\cite{stepanenko2025arxiv} 
\begin{equation}
    J_0 L_ \simeq 1.13031\,(N-1)
    , 
\end{equation}
so that asymptotic slope is only $1.76 \%$ larger than the rigorous global bound above. Based on that, we claim that the found time-optimal solution closely approaches the quantum speed limit possible in the nearest-neighbor coupled lattices of identical waveguides with the constraint on the sum of squares of the couplings.

\section{III. Projective quantum speed and state-dependent non-adiabaticity}
\label{sec:quantum_speed_adiabaticity}

In this section, we discuss two independent quantities characterizing optimal transport protocols, when the evolving state $\ket{\psi}$ populates many instantaneous eigenstates simultaneously: 

1) \textbf{normalized geometric Fubini--Study speed} $\mathcal N_\psi$ as a measure of how rapidly the evolving quantum state moves through the projective Hilbert space for a given coupling resource; 

2) the \textbf{non-adiabaticity} $\eta_\psi$ as a measure of how strongly the instantaneous eigenspaces themselves move relative to the state, i.e., how far the dynamics departs locally from the ideal adiabatic following.

\subsection{A. Normalized geometric Fubini--Study speed $\mathcal N_\psi$}

For the evolving pure state, the Fubini--Study line element is
\begin{equation}
ds_{\rm FS}^{2}
=
\langle d\psi|d\psi\rangle
-
|\langle\psi|d\psi\rangle|^{2}.
\label{eq:FSmetric}
\end{equation}
Using the Schr\"odinger equation (with $\hbar=1$), 
$
i\,|\partial_z\psi\rangle=H|\psi\rangle
$, Eq.~\eqref{eq:FSmetric} yields
\begin{equation}
\left(\frac{ds_{\rm FS}}{dz}\right)^2
=
\langle H^2\rangle-\langle H\rangle^2
\equiv
(\Delta k)^2,
\end{equation}
where $k$ denotes the eigenvalues of the Hamiltonian (propagation constants). Hence unnormalized Fubini-Study speed reads 
\begin{equation}
%\boxed{
v_{\rm FS}(z)
\equiv
\frac{ds_{\rm FS}}{dz}
=
\Delta k(z).
%}
\label{eq:FSspeed}
\end{equation}

For the nearest-neighbour coupled tight-binding Hamiltonian
\begin{equation}
H(z)
=
\sum_{m=1}^{N-1}
J_m(z)
\left(
|m\rangle\langle m+1|
+
|m+1\rangle\langle m|
\right),
\end{equation}
we define the instantaneous root-mean-square (RMS) coupling resource as in the main text: 
\begin{equation}
\tilde{J} (z)
=
\sqrt{\sum_{m=1}^{N-1}J_m^2 (z)} .
\label{eq:Jrms}
\end{equation}
The nearest-neighbor Hamiltonian with vanishing on-site detunings possesses chiral (sublattice) symmetry. Indeed, the operator $\Gamma=\sum_{m=1}^{N}(-1)^{m-1}|m\rangle\langle m|$, which assigns opposite signs to odd and even lattice sites, satisfies $\Gamma^2=I$ and $\Gamma H(z)\Gamma=-H(z)$. Grouping the odd and even sites into two sublattices, the Hamiltonian takes the block-off-diagonal form
\begin{equation}
H
=
\begin{pmatrix}
0&B\\
B^\dagger&0
\end{pmatrix},
\end{equation}
We designate $\|B\|_{\mathrm{op}}=\max_{\|v\|=1}\|Bv\|$ as the operator norm (the largest singular value), while 
$\|B\|_{\mathrm F}
=\sqrt{\operatorname{Tr}(B^\dagger B)}
=\sqrt{\sum_{m=1}^{N-1}J_m^2}
=\widetilde J$
as the Frobenius norm. For any normalized state $|\psi\rangle$, we have
\begin{equation}
\begin{aligned}
\Delta k
=\sqrt{\langle H^2\rangle_\psi
          -\langle H\rangle_\psi^2}
\leq\sqrt{\langle H^2\rangle_\psi}
=\|H\psi\|
\leq\|H\|_{\mathrm{op}}
=\|B\|_{\mathrm{op}}
\leq\|B\|_{\mathrm F}
=\widetilde J.
\end{aligned}
\end{equation}
The equality of the operator norms follows from the fact that the nonzero eigenvalues of $H$ are the positive and negative singular values of $B$. For the single-site initial state $|\psi(0)\rangle=|1\rangle$ and real nearest-neighbor couplings, the amplitudes retain the form $\psi_m(z)=(-i)^{m-1}x_m(z)$ with real $x_m(z)$. Consequently, $\langle H(z)\rangle_\psi=0$ at all $z$, and the first inequality is saturated. 
Equivalently, the evolving state satisfies $\langle\psi|\partial_z\psi\rangle=0$, corresponding to parallel transport in projective Hilbert space. 
This motivates the definition of the dimensionless \textbf{normalized Fubini--Study speed} for such NN-coupled Hamiltonians as 
\begin{equation}
\mathcal N_\psi(z)
=
\frac{\sqrt{ \Delta k(z) }}{\tilde{J}(z)}
=
\frac{v_{\rm FS}(z)}{\tilde{J}(z)},
\qquad
0\leq\mathcal N_\psi\leq 1. 
\label{eq:NEdef}
\end{equation}
$\mathcal N_\psi$ can thus be interpreted as an \textbf{instantaneous quantum speed utilization}: it measures how much of the available coupling resource translates into the motion of the quantum state. 
The total projective length of the trajectory in Hilbert space is 
\begin{equation}
L_{\rm FS}
=
\int_0^L ds_{\rm FS}
=
\int_0^L \Delta k(z)\,dz
=
\int_0^L
\tilde{J}(z)\mathcal N_\psi(z)\,dz .
\label{eq:LFS}
\end{equation}
With the coupling resource conventions as in the main text, 
\begin{equation}
\mathcal R_{\rm int}
=
\int_0^L \tilde{J}(z)\,dz,
\qquad
\mathcal R_{\rm peak}
=
L\,
\max_z \tilde{J} (z),
\label{eq:Rresources}
\end{equation}
the resource-weighted mean normalized Fubini--Study speed (projective-speed utilization) is 
\begin{equation}
\overline{\mathcal N}_{\psi}
=
\frac{
\int_0^L \tilde{J}(z)\mathcal N_\psi(z)\,dz
}{
\int_0^L \tilde{J}(z)\,dz
}
=
\frac{L_{\rm FS}}{\mathcal R_{\rm int}} .
\label{eq:NEaverage}
\end{equation}
If $\tilde{J}$ is constant (which applies to sequential swaps, perfect transfer and our optimal protocol), this reduces to the ordinary time average $\overline{\mathcal N}_{\psi} = L^{-1}\int_0^L\mathcal N_\psi\,dz$. %and $\mathcal R_{\rm int}=\mathcal R_{\rm peak}=LJ_{\rm rms}$.
At the same time, Eq.~\eqref{eq:NEdef} and Eq.~\eqref{eq:Rresources} yield 
\begin{equation}
\mathcal R_{\rm int}
=
\int_0^L
\frac{v_{\rm FS} dz}{\mathcal N_\psi(z)}
=
\int_\gamma
\frac{ds_{\rm FS}}{\mathcal N_\psi},
\label{eq:Rpath}
\end{equation}
where $\gamma$ is the curve in projective Hilbert space that the quantum state travels along. Thus, smaller target coupling resource $R_{\rm int}$ could be achieved by the two independent means: minimizing trajectory length in projective space and maximizing the Fubini--Study speed.

\subsection{B. Non-adiabaticity measure for the evolving state occupying several instantaneous eigenstates}

Let $|n(z)\rangle$ be the instantaneous eigenstates of the evolving Hamiltonian: 
\begin{equation}
H(z)|n(z)\rangle
=
k_n(z)|n(z)\rangle
\end{equation}
while the actual state could be expanded through them as 
\begin{equation}
|\psi(z)\rangle
=
\sum_n c_n(z)|n(z)\rangle .
\label{eq:instant_expansion}
\end{equation}
The instantaneous eigenvectors have an arbitrary gauge freedom, 
$
|n(z)\rangle
\rightarrow
e^{i\chi_n(z)}|n(z)\rangle
$. 
Consequently, an adiabatic reference state must be invariant under this gauge change. 
Over an infinitesimal interval $dz$, the locally adiabatic continuation
of Eq.~\eqref{eq:instant_expansion} satisfying such gauge invariance is
\begin{equation}
|\psi_{\rm ad}(z+dz;z)\rangle
=
\sum_n
c_n(z)
e^{-ik_n(z)dz}
e^{-\langle n|\partial_z n\rangle dz}
|n(z+dz)\rangle, 
\label{eq:local_ad_ref}
\end{equation}
where the infinitesimal parallel-transport factor (Berry phase)
$e^{-\langle n|\partial_z n\rangle dz}$
ensures that under a gauge transformation,
$
\langle n|\partial_z n\rangle
\rightarrow
\langle n|\partial_z n\rangle+i\partial_z\chi_n
$, 
and the additional phase is exactly canceled in Eq.~\eqref{eq:local_ad_ref}. 
%In the parallel-transport gauge $\langle n|\partial_z n\rangle=0$, this factor is 1 

Expanding
\begin{align}
e^{-ik_n dz}
&=
1-ik_n dz+O(dz^2),
\\
e^{-\langle n|\partial_z n\rangle dz}
&=
1-\langle n|\partial_z n\rangle dz+O(dz^2),
\\
|n(z+dz)\rangle
&=
|n\rangle+|\partial_z n\rangle dz+O(dz^2),
\end{align}
results in
\begin{align}
|\psi_{\rm ad}(z+dz;z)\rangle
=
|\psi\rangle
-iH|\psi\rangle dz
+
\sum_n c_n
(1-|n\rangle\langle n|)
|\partial_z n\rangle dz
+
O(dz^2).
\label{eq:adexpand}
\end{align}
At the same time, the generally non-adiabatic true Schr\"odinger evolution is
\begin{equation}
|\psi(z+dz)\rangle
=
|\psi\rangle-iH|\psi\rangle dz+O(dz^2),
\end{equation}
so the local difference of the actual and adiabatic-continuation wavefunctions is 
\begin{equation}
|\delta\psi\rangle
\equiv
|\psi(z+dz)\rangle
-
|\psi_{\rm ad}(z+dz;z)\rangle
=
-
\sum_n
c_n(1-|n\rangle\langle n|)
|\partial_z n\rangle dz
+
O(dz^2).
\label{eq:deltapsi}
\end{equation}
Using completeness, 
$
1-|n\rangle\langle n|
=
\sum_{m\neq n}|m\rangle\langle m|
$, Eq.~\eqref{eq:deltapsi} to the first order in small $dz$ becomes
\begin{equation}
\frac{|\delta\psi\rangle}{dz}
=
-\sum_m|m\rangle
\left[
\sum_{n\neq m}
c_n\langle m|\partial_z n\rangle
\right].
\end{equation}
The derivative $\ket{\delta\psi}/dz$ contains possible contribution of the global phase rotation. This is irrelevant for our purposes of adiabaticity characterization and therefore we subtract the phase-rotation part of $|\delta\psi\rangle$ by projecting out the part parallel to $|\psi(z)\rangle$: 
$
|\delta\psi_\perp\rangle
=
(1-|\psi\rangle\langle\psi|)|\delta\psi\rangle
$. 
Thus, we finally introduce the non-adiabaticity parameter as 
\begin{align}
\eta^2_\psi(z) \tilde{J}^2 
&=
\lim_{dz\rightarrow0}
\frac{
\langle \delta\psi_\perp|\delta\psi_\perp\rangle
}{dz^2}
=
\lim_{dz\rightarrow0}
\frac{
\langle\delta\psi|\delta\psi\rangle
-
|\langle\delta\psi|\psi\rangle|^2
}{dz^2}
=\nonumber \\
&=
\sum_m
\left|
\sum_{n\neq m}
c_n \frac{
\langle m|\partial_z H|n\rangle
}{
k_n-k_m
}
\right|^2 
- 
\left|
\sum_{m} 
\sum_{n\neq m}
c_m^* c_n \frac{
\langle m|\partial_z H|n\rangle
}{
k_n-k_m
}
\right|^2
. 
\label{eq:etapsidef}
\end{align}

Note that the $\eta_\psi$ quantity could also be defined through the counter-diabatic Hamiltonian~\cite{Berry2009Aug} 
\begin{equation}
H_{\rm CD}
=
i\sum_n
\left(
|\partial_z n\rangle\langle n|
-
\langle n|\partial_z n\rangle
|n\rangle\langle n|
\right).
\label{eq:HCD}
\end{equation}
Indeed, Eq.~\eqref{eq:deltapsi} then translates into 
$
|\delta\psi\rangle
=
iH_{\rm CD}|\psi\rangle\,dz+O(dz^2)
$, thus, 
$
(\eta_\psi^{\rm vec})^2
=
\langle H_{\rm CD}^2\rangle_\psi 
$, while 
\begin{equation}
%\boxed{
\eta^2_\psi \tilde{J}^2 
= 
\langle H_{\rm CD}^2\rangle_\psi 
- 
\langle H_{\rm CD}\rangle_\psi^2 
=
\operatorname{Var}_{\psi(z)}
[H_{\rm CD}(z)]
. 
%}
\label{eq:etapsidef}
\end{equation}
This simple form of the non-adiabaticity measure is readily generalized to the case of the Hamiltonian containing degenerate subspaces to obtain a quantity invariant under arbitrary time-dependent rotations inside the degenerate eigenspace. 
This is achieved by expressing the counter-diabatic Hamiltonian through the corresponding spectral projectors. %\textcolor{red}{(Kato generator)}. 

Interestingly, one can show that $\eta^2_\psi \tilde{J}^2$ is related to the Fubini--Study speed in the adiabatically co-moving frame. Indeed, 
the transitionless (ideal adiabatic) propagator of the Hamiltonian $H_{\rm CD}$, $\aD(0)=I$ obeys the equation~\cite{Suzuki2020Jul} 
\begin{equation}
 i\partial_z\aD=(H+\HC)\aD.
 \label{eq:adprop}
\end{equation}
For the actual state evolving according to the full Hamiltonian $H$, introduce the adiabatically moving frame
\begin{equation}
 |\chi(z)\rangle=\aD^\dagger(z)|\psi(z)\rangle.
\end{equation}
Using the two Schr\"odinger equations and differentiating gives
\begin{align}
 i\partial_z|\chi\rangle
 &=i(\partial_z\aD^\dagger)|\psi\rangle
    +\aD^\dagger H|\psi\rangle
    =-\aD^\dagger(H+\HC)|\psi\rangle
    +\aD^\dagger H|\psi\rangle
    =\underbrace{\bigl(-\aD^\dagger\HC\aD\bigr)}_{H_{\mathrm{rel}}}|\chi\rangle.
 \label{eq:relative}
\end{align}
The Fubini--Study speed of this relative state is therefore
\begin{align}
 v_{\FS}^{(\mathrm{rel})}
 &=\sqrt{\langle\partial_z\chi|\partial_z\chi\rangle
             -|\langle\chi|\partial_z\chi\rangle|^2}
  =\sqrt{\Var_\chi(H_{\mathrm{rel}})}
  =\sqrt{\Var_\psi(\HC)}.
\end{align}
The last equality follows from $|\chi\rangle=\aD^\dagger|\psi\rangle$ and $H_{\mathrm{rel}}=-\aD^\dagger\HC\aD$: simultaneous unitary conjugation preserves variance, and the minus sign cancels. Thus, 
\begin{equation}
v_{\FS}^{(\mathrm{rel})}(z)=\Jt(z)\,\eta_\psi(z)
. 
\label{eq:result}
\end{equation}

Furthermore, if only one instantaneous eigenstate $|n(z)\rangle$ is populated,
Eq.~\eqref{eq:etapsidef} reduces to
\begin{align}
\eta^2_n \tilde{J}^2 
=
\langle\partial_z n|
(1-|n\rangle\langle n|)
|\partial_z n\rangle
=
\langle\partial_z n|\partial_z n\rangle
-
|\langle n|\partial_z n\rangle|^2
, 
\label{eq:quantummetric}
\end{align}
which precisely corresponds to the \textit{Fubini--Study speed} squared, or the quantum metric evaluated along the Hamiltonian trajectory. 
Note that while Eq.~\eqref{eq:quantummetric} is the Fubini--Study speed of the instantaneous eigenstate, Eq.~\eqref{eq:FSspeed} is the Fubini--Study speed of the general evolving state.

For comparison between protocols we also use the resource-weighted average
\begin{equation}
\overline{\eta}_\psi
=
\frac{
\int_0^L \tilde{J}(z) \eta_\psi (z)\,dz
}{
\int_0^L \tilde{J}(z)\,dz
}
=
\frac{1}{
%L \tilde{J}_{\rm peak}^{\,2}
\mathcal R_{\rm int}
}
\int_0^L
\sqrt{ \operatorname{Var}_{\psi(z)}
[H_{\rm CD}(z)] } 
\,dz 
=
\frac{\int_0^L v_{\FS}^{(\mathrm{rel})}\,dz}{\mathcal R_{\mathrm{int}}}
=
\frac{L_{\FS}^{\rm (rel)}[\chi]}{\mathcal R_{\mathrm{int}}}
.
\label{eq:etaaverage}
\end{equation}
The global rescaling $H\rightarrow\lambda H$, $L\rightarrow L/\lambda$ leaves Eq.~\eqref{eq:etaaverage} invariant, whereas making a fixed-amplitude Hamiltonian evolution slower reduces $\overline{\eta}_\psi$, as expected for an non-adiabaticity characteristic.

One more useful state-resolved quantity discards coherent interference between the different occupied eigenstates: 
\begin{equation}
%\boxed{
\eta^2_{\rm sec} \tilde{J}^2 
=
\sum_n|c_n|^2
\sum_{m\neq n}
|\langle m|\partial_z n\rangle|^2
=
\sum_n |c_n|^2 g_n.
%}
\label{eq:etasec}
\end{equation}
Here $g_n = \langle\partial_z n|\partial_z n\rangle
-
|\langle n|\partial_z n\rangle|^2$ is the quantum metric of the $n^{\rm th}$ instantaneous eigenstate. Unlike $\eta_\psi$, Eq.~\eqref{eq:etasec} adds the adiabatic demands of the occupied sectors incoherently. This makes it useful as a secondary diagnostic when one wants to quantify how rapidly the occupied eigenspaces move themselves, rather than how strongly their combined coherent state departs from its adiabatic reference.

\subsection{C. Non-adiabaticity measure $\overline{\eta}_\psi$ for the stepwise switching protocol}

Finally, we calculate non-adiabaticity measure for the regularized stepwise switching protocol. 
Consider $N-1$ consecutive perfect swaps,
\begin{equation}
H_j=J\bigl(|j\rangle\langle j+1|+\mathrm{h.c.}\bigr),
\qquad
\tau_j=\frac{\pi}{2J},\quad j=1,\ldots,N-1.
\end{equation}
With $\widetilde J=\sqrt{\sum_j J_j^2}$, their total resource is 
\begin{equation}
\mathcal R_{\rm int}
=\int_0^L\widetilde J(z)\,dz
=(N-1)\frac{\pi}{2}.
\label{eq:seq_resource}
\end{equation}
During each constant-coupling interval, $H_{\rm CD}=0$.

Next we need to consider the moment of switching. We replace each discontinuous switch between adjacent bonds by
\begin{equation}
H_{\rm sw}(\theta)=J\left[
\cos\theta\bigl(|j\rangle\langle j+1|+\mathrm{h.c.}\bigr)
+\sin\theta\bigl(|j+1\rangle\langle j+2|+\mathrm{h.c.}\bigr)
\right],
\label{eq:seq_switch}
\end{equation}
where $\theta$ changes from 0 to $\pi/2$ monotonically over a duration $\delta$.
Throughout the switch,
$\widetilde J=J$ and $\|H_{\rm sw}\|=J$.

Introducing the bright and dark states
\begin{equation}
\begin{aligned}
|B\rangle&=\cos\theta|j\rangle+\sin\theta|j+2\rangle,\\
|D\rangle&=-\sin\theta|j\rangle+\cos\theta|j+2\rangle,
\end{aligned}
\end{equation}
the instantaneous eigenstates are
$|\pm\rangle=(|B\rangle\pm|j+1\rangle)/\sqrt2$
and $|D\rangle$, with eigenvalues $\pm J,0$.
Their counterdiabatic Hamiltonian is
\begin{equation}
H_{\rm CD}
=
i\dot\theta\bigl(|D\rangle\langle B|
                    -|B\rangle\langle D|\bigr)
=
i\dot\theta\bigl(
|j+2\rangle\langle j|-|j\rangle\langle j+2|
\bigr).
\label{eq:seq_HCD}
\end{equation}
At an ideal switching instant, the transported state is
$|\psi\rangle=e^{i\chi}|j+1\rangle$, so that
\begin{equation}
H_{\rm CD}|\psi\rangle=0,
\qquad
v_{\rm FS}^{(\rm rel)}
=\sqrt{\operatorname{Var}_{\psi}(H_{\rm CD})}
=\widetilde J\eta_\psi=0.
\end{equation}

%Finite-switching-time bound 
For a switch beginning from $|j+1\rangle$, Schr\"odinger evolution and $\|H_{\rm sw}\|=J$ imply 
\begin{equation}
\sqrt{|\psi_j(s)|^2+|\psi_{j+2}(s)|^2}
\le Js,\qquad 0\le s\le\delta.
\end{equation}
Using Eq.~\eqref{eq:seq_HCD}, we obtain
\begin{equation}
v_{\rm FS}^{(\rm rel)}
=
\sqrt{\operatorname{Var}_{\psi}(H_{\rm CD})}
\leq
\|H_{\rm CD}|\psi\rangle\|\\
=
|\dot\theta|
\sqrt{|\psi_j|^2+|\psi_{j+2}|^2}
\le|\dot\theta|Js. 
\end{equation}
Hence, for the first switch, 
\begin{equation}
\int_{\rm sw}v_{\rm FS}^{(\rm rel)}\,dz
\leq 
J\delta\int_0^\delta|\dot\theta|\,ds
=
\frac{\pi}{2}J\delta.
\label{eq:seq_first_bound}
\end{equation}

For successive switches, deviations from the ideal stepwise protocol accumulate. Denote by $|b_k\rangle=(-i)^k|k+1\rangle$ the ideal state at the beginning of the $k$-th switch, and by $|a_k\rangle$ the actual state in the finite-switching-time protocol at the same instant. Define their difference as $d_k=\||a_k\rangle-|b_k\rangle\|$, with $d_1=0$.

Since $\|U_{\rm sw}(s)-I\|\le Js$ for $0\le s\le\delta$, each switch increases this difference by at most $J\delta$. The intervening perfect swaps are identical in both protocols and preserve the difference by unitarity. Consequently, 
\begin{equation}
d_{k+1}
\leq 
d_k+J\delta,
\qquad d_k\le(k-1)J\delta.
\end{equation}
During the $k$-th switch, the actual state 
$|\psi_k(s) \rangle = U_{{\rm sw},k}(s)|a_k\rangle$
therefore satisfies
\begin{equation}
\||\psi_k(s)\rangle-|b_k\rangle\|
\leq d_k+Js
\leq kJ\delta. 
\end{equation}
Since $H_{\rm CD}|b_k\rangle=0$ and
$\|H_{\rm CD}\|=|\dot\theta|$, we obtain
\begin{equation}
v_{\rm FS}^{(\rm rel)}
\leq
\|H_{\rm CD}|\psi_k(s)\rangle\|
=
\|H_{\rm CD}(|\psi_k(s)\rangle-|b_k\rangle)\|
\leq
|\dot\theta|\,kJ\delta.
\end{equation}
For a monotonic complete switch,
$\int_0^\delta|\dot\theta|\,ds=\pi/2$, hence
\begin{equation}
\int_{{\rm sw},k}v_{\rm FS}^{(\rm rel)}\,ds
\le\frac{\pi}{2}kJ\delta.
\end{equation}
Summing over the $N-2$ switches yields
\begin{equation}
L_{\rm FS}^{(\rm rel)}
\le\frac{\pi}{2}J\delta\sum_{k=1}^{N-2}k
=\frac{\pi}{4}(N-2)(N-1)J\delta.
\end{equation}
The finite-$\delta$ resource is
\begin{equation}
\mathcal R_{\rm int}
=(N-1)\frac{\pi}{2}+(N-2)J\delta.
\end{equation}
Thus,
\begin{equation}
\overline{\eta}_\psi
\le
\frac{\pi(N-2)(N-1)J\delta/4}
     {(N-1)\pi/2+(N-2)J\delta}
\le\frac{N-2}{2}J\delta.
\label{eq:seq_eta_bound}
\end{equation}
For $N=10$, this becomes
\begin{equation}
\overline{\eta}_\psi
\le\frac{18\pi J\delta}{9\pi/2+8J\delta}
\le4J\delta
\xrightarrow[\delta\to0]{}0.
\end{equation}
Therefore, the resource-averaged state-dependent nonadiabaticity vanishes at least linearly with the switching duration, despite finite physical state-space speed.

\section{IV. Polarization-dependent coupling and the shifted operating wavelength}
\label{sec:polarization_coupling}

Femtosecond-laser-written waveguides can exhibit weak modal birefringence arising from their asymmetric cross-section and inscription-induced stress, which modifies the evanescent couplings of orthogonal polarizations~\cite{Pitsios2017Pol,Dyakonov2017Coupler}.
To assess this effect in our system, we model two horizontally separated elliptical waveguides using a smoothed step-index profile, 
\begin{align}
 n_p(x,y)&=n_b+\Delta n_p
 [\chi(x-d/2,y)+\chi(x+d/2,y)],\\
 \chi(x,y)&=\left[1+\exp\!\left(
 \frac{2a}{w}
 \left(\sqrt{\frac{x^2}{a^2}+\frac{y^2}{b^2}}-1\right)
 \right)\right]^{-1},
\end{align}
where $p=H,V$, $d$ is the center-to-center separation, background refractive index is $n_b=1.48$, $a=2\,\mu\mathrm{m}$ (horizontal), $b=6\,\mu\mathrm{m}$ (vertical), and $w=0.35\,\mu\mathrm{m}$.

The scalar transverse dimer modes satisfy
\begin{equation}
 \left[\nabla_\perp^2+k_0^2(n_p^2-n_b^2)\right]
 \phi_{\pm,p}=q_{\pm,p}\phi_{\pm,p},
 \qquad k_0=2\pi/\lambda.
\end{equation}
We discretize this equation using second-order finite differences
($0.35\,\mu\mathrm{m}$ grid spacing, Dirichlet boundaries at
$|x|=d/2+32\,\mu\mathrm{m}$ and
$|y|=23\,\mu\mathrm{m}$).

The coupling is obtained from half the propagation-constant splitting of the fundamental symmetric and antisymmetric dimer modes, $J_p=(\beta_{+,p}-\beta_{-,p})/2$, where $\beta_{\pm,p}=\sqrt{k_0^2n_b^2+q_{\pm,p}+\delta q_{\pm,p}}$. Following the first-order vector perturbation theory for weakly guiding optical waveguides~\cite{SnyderYoung1978,Huang1990}, we include the polarization-dependent correction 
\begin{equation}
 \delta q_{\pm,p}=
 -\frac{\int\phi_{\pm,p}
 (\partial_p\phi_{\pm,p})\,\partial_p\ln(n_p^2)
 \,d^2\mathbf r}
 {\int|\phi_{\pm,p}|^2\,d^2\mathbf r},
 \quad \partial_H=\partial_x,\quad\partial_V=\partial_y.
\end{equation}
This correction to $J_p$ is small (below $0.1\%$ for representative separations); the dominant polarization dependence is modeled by the effective index contrasts $\Delta n_p$. 

At $\lambda_H=730\,$nm, fitting the measured $J_H^{\mathrm{exp}}(d)=16.49 \exp(-0.14 d)\,$~rad/cm (where $d$ is in $\mu$m) gives $\Delta n_H=5.90\times10^{-4}$. The calculated coupling follows $J_H(d)\simeq16.46 \exp(-0.14 d)\,$rad/cm.

At $\lambda_V=765\,$nm, retaining the same contrast produces stronger coupling: for example, $J_V(20\,\mu\mathrm{m}) = 1.121\,$rad/cm, compared with $J_H(20\,\mu\mathrm{m}) = 0.988\,$rad/cm at 730~nm. Introducing the effective V-polarized contrast $\Delta n_V=6.65\times10^{-4}$ approximately restores the design coupling profile:
\begin{equation}
\begin{array}{c|cccc}
d\;(\mu\mathrm{m})&16&20&24&28\\\hline
J_H(730\,\mathrm{nm})&1.770&0.988&0.566&0.329\\
J_V(765\,\mathrm{nm})&1.833&1.008&0.569&0.326
\end{array}
\quad\mathrm{rad/cm}.
\end{equation}

The contrast difference
$\Delta n_V-\Delta n_H=7.5\times10^{-5}$
corresponds to a calculated isolated-waveguide modal birefringence of approximately $2.1\times10^{-5}$ at 765~nm, comparable to reported values for laser-written waveguides
\cite{Pitsios2017Pol}. 

Thus, weak birefringence can compensate the wavelength dependence of the coupling and provide comparable transfer conditions for the two polarizations. 

\begin{figure}
    \centering
    \includegraphics[width=0.9\linewidth]{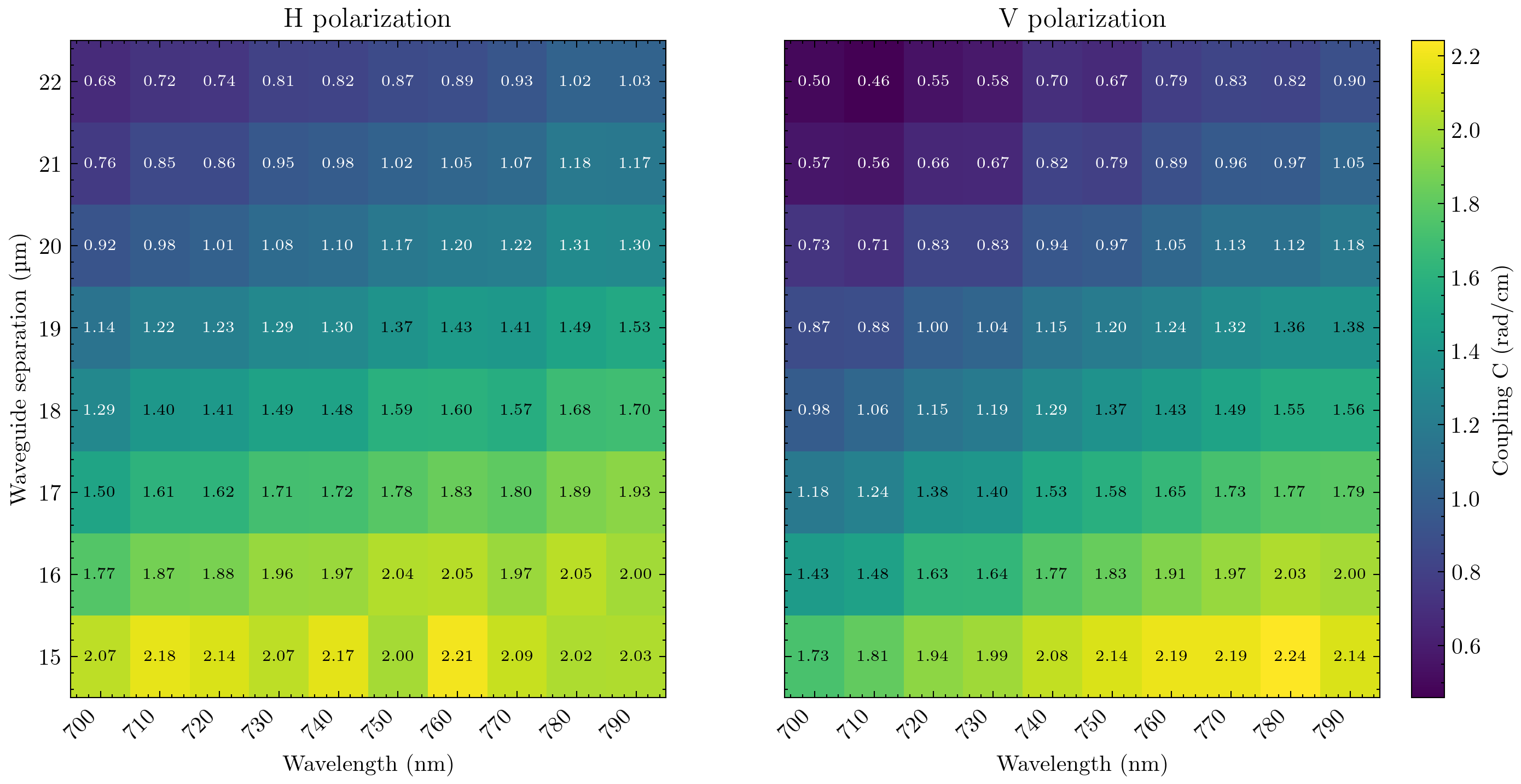}
    \caption{Coupling constants of a dimer as a function of wavelength and separation distance, for horizontal (H) and vertical (V) polarization.}
    \label{fig:coupling_exp}
\end{figure}

Experimentally, we can observe this weak birefringence in Fig. \ref{fig:coupling_exp} by sweeping the excitation wavelength and separation distance of multiple dimers and calculating their coupling constants using:
\begin{align}
    J=\frac{1}{L}\arctan(\sqrt{P_2/P_1})\ ,
\end{align}
where $L=6$ mm, and $P_i$ represent the power in each waveguide.
For vertical polarization, the coupling constants are weaker and decay more rapidly as the separation distance increases, which indicates a higher effective refractive index contrast.

\section{V. Beam propagation method}

The propagation of the electric field through a photonic structure may be modeled using the scalar paraxial wave equation.
\begin{equation}
-2ik_0n_0\frac{\partial}{\partial z}E(\textbf{r}) = \left[\nabla^2_\perp + k_0^2\left(n^2(\textbf{r}) - n_0^2\right)\right] E(\textbf{r}),
\label{eqn:scalarparaxial}
\end{equation}
where $\nabla^2_\perp \equiv \partial^2/\partial x^2 + \partial^2/\partial y^2$ is the transverse Laplacian, $k_0$ is the vacuum wavenumber, and $n(x,y)$ is the refractive index profile. The wavelength used for simulations was in the range $\lambda_0 \equiv 2\pi/k_0 = 700$--$800~\mathrm{nm}$, while the refractive index contrast $\Delta n(x,y)$ of a single waveguide was modeled as $
\Delta n(x,y) \equiv n(x,y) - n_0 = \Delta n \tanh\left\{33\exp\left[-(x/w_x)^2 - (y/w_y)^2\right]\right\},
$ with $w_x = 1.0~\mathrm{\mu m}$, $w_y = 2.4~\mathrm{\mu m}$, $n_0 = 1.48$, and $\Delta n = 5.8 \times 10^{-4}$. Equation~\ref{eqn:scalarparaxial} was integrated using a scalar Beam Propagation Method \cite{bpmkawano}. We tune the waveguide parameters such that the numerical output profiles approximately match the experimental results in dimer dynamics. We sweep the wavelength from 700 nm to 800 nm and integrate the beam propagation via the scalar paraxial equation (Eq. \ref{eqn:scalarparaxial}) up to a propagation distance of 53 mm.

\section{VI. Experimental transfer profiles}

\begin{figure}[h!]
    \centering
    \includegraphics[width=0.99\linewidth]{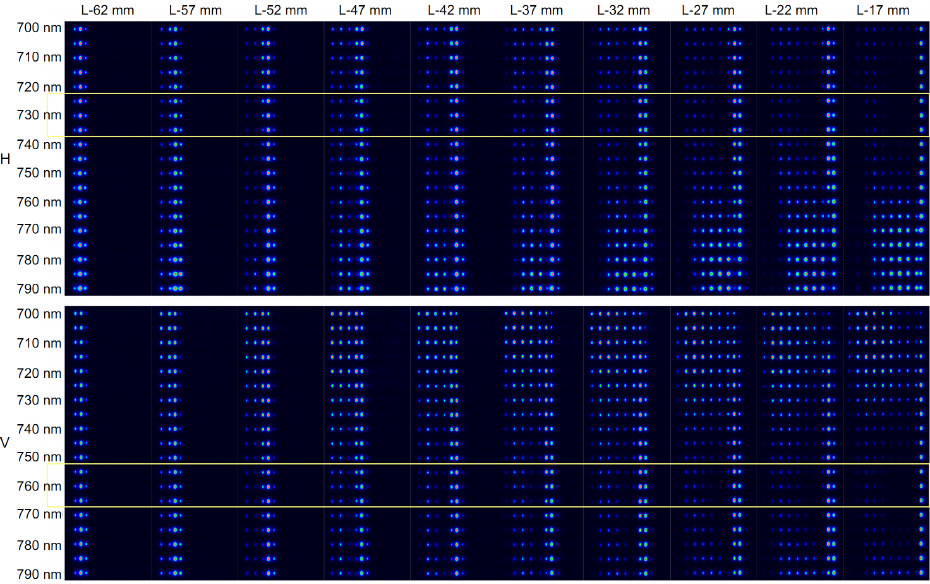}
    \caption{Experimental output profiles at respective propagation lengths and excitation wavelengths for the localized end-waveguide input field with horizontal (H) and vertical (V) polarization, respectively.} 
    \label{fig:profiles}
\end{figure}

Fig.~\ref{fig:profiles} shows the experimental profiles of the output field for the single edge-waveguide input excitation with horizontal (H) and vertical (V) polarization at respective propagation lengths and working wavelengths. 
The yellow regions show two representative regions of near-perfect transfer for respective polarizations. 
The extracted intensities were used in Fig.~2(c) in the main text.

%\newpage

\bibliography{ref.bib}